\documentclass[11pt,a4paper]{article}

\usepackage[
  a4paper,
  left=2.5cm,
  right=2.5cm,
  top=2cm,
  bottom=3cm
]{geometry}

\usepackage{booktabs}
\usepackage{graphicx}
\usepackage{multirow}
\usepackage{amsmath,amssymb,amsfonts}
\usepackage{amsthm}
\usepackage{comment}
\usepackage[title]{appendix}
\usepackage{xcolor}
\usepackage{textcomp}
\usepackage{manyfoot}
\usepackage{algorithm}
\usepackage{algorithmicx}
\usepackage{algpseudocode}
\usepackage{listings}
\usepackage{bm}
\usepackage{xr}
\usepackage[authoryear,sort&compress]{natbib}
\usepackage{authblk}
\usepackage{hyperref}
\newcommand{\E}{\mathbb{E}}
\newcommand{\dd}{\,\mathrm{d}}
\newcommand{\bias}{\operatorname{Bias}}

\newcommand{\iae}{\operatorname{IAE}}

\theoremstyle{plain}

\theoremstyle{definition}

\theoremstyle{remark}

\title{Bias Correction for Weibull Competing-Risks Models with Sparse Events: Parameter and Hazard Performance}

\author[1,2]{Paula Staudt\thanks{Corresponding author:
paula.staudt@uniklinik-freiburg.de}}
\author[1]{Luke Breitner}
\author[3]{Zoe Kristin Lange}
\author[3]{Holger Dette}
\author[4,5]{Jan Hasenauer}
\author[2,6]{Nadine Binder}

\affil[1]{Institute of Medical Biometry and Statistics,
Faculty of Medicine and Medical Center, University of Freiburg, Germany}

\affil[2]{Freiburg Center for Data Analysis, Modeling and AI,
University of Freiburg, Germany}

\affil[3]{Department of Mathematics, Ruhr University Bochum, Bochum, Germany}

\affil[4]{Bonn Center for Mathematical Life Sciences, University of Bonn, Bonn, Germany}

\affil[5]{Life \& Medical Sciences Institute, University of Bonn, Bonn, Germany}

\affil[6]{Institute of General Practice/Family Medicine,
Medical Center and Faculty of Medicine, University of Freiburg, Germany}

\begin{document}
\maketitle

\begin{abstract} Maximum likelihood estimators of parametric survival models can be substantially biased when few events are observed for a particular cause, especially in the presence of censoring. In competing-risks studies, only the first of several possible event types is observed, and some event types may occur rarely, aggravating this problem. Bias corrections such as the Cox-Snell method reduce the leading parameter bias of maximum likelihood estimates, but they have not been formulated for censored Weibull competing-risks models, and their effect on the corresponding hazard functions, which are of primary interest, has not been examined. We develop a first Cox-Snell correction for Weibull competing-risks models with an arbitrary number of causes, calculated in log-shape-log-rate coordinates, and combine it with a first-order adjustment for transformation bias. We evaluate this new combined correction in a three-cause simulation with parameters derived from a urology application, in the urology data themselves, and in a subsampling study based on Women's Interagency HIV Study data. 
At the parameter level, the combined correction generally reduces absolute empirical bias in the simulation, shifts the urological estimates in the direction expected to counter the positive biases of the maximum likelihood estimates observed in the simulation, and brings the mean subsample estimates closer to the corresponding full-data maximum likelihood estimates.
However, improvements in parameter estimation do not consistently translate into more accurate hazard functions.
An extended single-outcome reproduction shows a similar mismatch between parameter and hazard performance.
These findings demonstrate that reducing bias in individual parameters does not necessarily improve the corresponding hazard functions. When the hazard curve is the primary estimand, corrections should target hazard performance directly.
\end{abstract}


\section{Introduction}
\label{sec1}
Competing risks occur when individuals can experience different event types, but only the first event is observed.
They arise naturally in multistate analyses of clinical pathways, including hospital readmissions after treatment \citep{aalen_survival_2008,andersen_multi-state_2002,beyersmann_competing_2012}.

The motivating problem arises from previous analyses of clinical pathways following prostate-cancer surgery.
Using routine-care data from the Department of Urology at the University Medical Center Freiburg, \cite{binder_similarity_2022} compared post-surgical pathways using competing-risks models with constant transition intensities. \cite{mollenhoff_testing_2024} extended this framework to more flexible time-dependent parametric competing-risks models, including Weibull models.
These analyses involved moderate overall sample sizes but only small numbers of events for some transitions.
This sparse cause-specific event information motivates an investigation of the finite-sample accuracy of the estimated parameters and hazard functions.

Parametric Weibull competing-risks models are attractive in this setting because each cause-specific hazard is described by only two parameters, a shape and a rate parameter, while allowing decreasing, constant, or increasing hazard patterns over time.
Although ordinary maximum likelihood estimators (MLEs) are consistent under standard regularity conditions, finite-sample bias may be substantial when event information is sparse.
This sensitivity is already apparent in the single-outcome Weibull model, where the shape estimator is particularly affected by small samples and censoring \citep{makalic_maximum_2023}. 

Analytical bias reduction can help to tackle the aforedescribed problems. 
The Cox--Snell (CS) approach estimates the leading first-order bias of the MLE and subtracts it from the original estimate \citep{menezes_bias-corrected_2021}. 
By contrast, Firth's method modifies the score equations to remove first-order bias preventively \citep{firth_bias_1993}. 
We focus on the corrective Cox--Snell approach. 
Analytical Cox--Snell corrections have previously been derived for single-outcome two-parameter Weibull models, both without censoring \citep{chen_bias_2017} and under type-I censoring \citep{makalic_maximum_2023}.
For competing-risks data, Cox--Snell corrections were formulated for exponential models and, under a common shape parameter, for Weibull models with complete data \citep{schlosser_bias_2024}.
However, these corrections do not cover censored Weibull competing-risks models with cause-specific shape parameters, were not formulated in log-shape--log-rate coordinates, and do not address the effect of parameter correction on the resulting cause-specific hazard functions.
Extending the Cox--Snell correction to these models raises two issues.
First, although the observed log-likelihood is additive over causes, the expectations entering the Cox--Snell bias terms must be evaluated under the joint competing-risks distribution induced by all causes. 
Second, we calculate the correction in log-shape--log-rate coordinates to ensure that the back-transformed parameter estimates remain positive. 
However, exponentiation is nonlinear and may introduce additional transformation bias even after the leading bias has been removed for the log parameters \citep{rainey_transformation-induced_2017}. 

This study makes two methodological contributions. 
First, we formulate the Cox--Snell correction for Weibull competing-risks models with an arbitrary number of causes in the shape--rate parametrization. 
The implementation and simulation considered here use three causes. 
Second, we add a componentwise first-order transformation-bias (TB) adjustment when returning CS-corrected log-shape and log-rate estimates to the original parameter scale. 
This resulting two-step procedure, consisting of the Cox--Snell correction followed by the transformation-bias adjustment, is denoted CS+TB.
We assess the Cox--Snell bias correction on the log-parameter scale.
On the original parameter scale, CS is reported as an intermediate step, allowing the effect of the Cox--Snell correction to be distinguished from that of the subsequent transformation-bias adjustment.
The primary original-scale parameter and hazard comparisons are between MLE and CS+TB.

Parameter performance is assessed using bias and root mean squared error (RMSE), and hazard performance using integrated absolute error (IAE).
We focus on cause-specific hazards because the motivating similarity analyses are based on cause-specific transition intensities \citep{binder_similarity_2022,mollenhoff_testing_2024}.
Cumulative incidence functions depend on all cause-specific hazards through
the overall survival function, but hazard errors need not translate directly into cumulative-incidence errors. Cumulative incidence was not evaluated in this study.
The central question is whether reduced parameter bias is accompanied by more accurate hazard estimates.
To clarify this relationship, we derive a first-order approximation that links errors in the shape and rate parameters to the resulting hazard error.
We investigate this question in a simulation study with known true parameters and hazard functions. 
We then apply the methods descriptively to the motivating urology data and conduct a subsampling study based on the Women's Interagency HIV
Study (WIHS), in which full-data MLEs serve as pragmatic reference values.
The competing-risks simulation follows the aims, data-generating
mechanisms, estimands, methods, and performance measures (ADEMP)
framework recommended by \citet{morris_using_2019}. 

The remainder of the paper is organized as follows.
Section~\ref{sec:model} defines the Weibull competing-risks model.
Sections~\ref{sec:cs} and~\ref{sec:tb} present the Cox--Snell and transformation-bias corrections, respectively. 
Section~\ref{sec:hazard-error-relation} derives the first-order relation between parameter and hazard errors.
Section~\ref{sec:crsim} describes the competing-risks simulation, Section~\ref{sec:application} applies the methods to the motivating urology data, and Section~\ref{sec:wihs} presents the WIHS subsampling study.
Additional competing-risks simulation scenarios, parameter--hazard diagnostics and the supporting single-outcome study are provided in the Supplementary Information.

\section{Weibull competing-risks model}
\label{sec:model}
We consider $J$ competing causes. For cause $j$, the Weibull hazard $h_j(t)$ and cumulative hazard $H_j(t)$ are given by
\begin{equation}
 h_j(t;k_j,\alpha_j)
 =
 k_j\alpha_jt^{k_j-1},
 \qquad
 H_j(t;k_j,\alpha_j)
 =
 \alpha_jt^{k_j},
 \label{eq:hazard}
\end{equation}
where $k_j>0$ is the shape parameter and $\alpha_j>0$ is the rate parameter. This Weibull form has previously been used for cause-specific hazards in competing-risks settings \citep{putter_relation_2020}. 
If $\lambda_j$ denotes the conventional Weibull scale parameter, then
\begin{equation*}
 \alpha_j=\lambda_j^{-k_j}.
\end{equation*}
For fixed $k_j$, the rate parameter $\alpha_j$ scales the cause-specific cumulative hazard $H_j(t)=\alpha_jt^{k_j}$ and equals $H_j(1)$, the cumulative hazard at one unit of follow-up.
The overall cumulative hazard and survival function are therefore given by  
\begin{equation*}
 H(t;\bm\theta)
 =
 \sum_{j=1}^J H_j(t)
 =
 \sum_{j=1}^J\alpha_jt^{k_j},
 \qquad
 S(t;\bm\theta)
 =
 \exp\{-H(t;\bm\theta)\},
\end{equation*}
where
\[
 \bm\theta=(k_1,\alpha_1,\ldots,k_J,\alpha_J)^\top.
\]
These relationships follow from the standard cause-specific hazard representation of competing risks
\citep{aalen_survival_2008,beyersmann_competing_2012}.

We consider $n$ patients with cause-specific hazards given in (1) with  common parameter vector $\bm \theta$. 
For individual $i = 1,\dots,n$, let $T_i$ denote the time to the first event, $C_i$ a right-censoring time, and $Y_i=\min(T_i,C_i)$.
We assume that each censoring time $C_i$ is independent of the corresponding competing event time and event type. 
The censoring times share a common distribution that does not depend on $\bm \theta$.
Define $d_{ij}=1$ if individual $i$ experiences cause $j$ at $Y_i$ and $d_{ij}=0$ otherwise, and let
\[
 \bm d_i=(d_{i1},\ldots,d_{iJ})^\top.
\] 
For a censored observation, $\bm d_i=\bm 0$. We assume that the observations $(Y_i, \bm d_i)$ are independent across individuals.
Administrative type-I censoring corresponds to the special case $C_i=\tau$ for all individuals.
Under independent censoring, the log-likelihood for $\bm\theta$, up to terms independent of $\bm \theta$, is
\begin{equation}
 \ell(\bm\theta)
 =
 \sum_{i=1}^n
 \left[
  \sum_{j=1}^J d_{ij}
  \{\log k_j+\log\alpha_j+(k_j-1)\log Y_i\}
  -
  \sum_{j=1}^J\alpha_jY_i^{k_j}
 \right].
 \label{eq:loglik}
\end{equation}
The log-likelihood in Equation~\eqref{eq:loglik} separates by cause, so each cause-specific parameter pair can be estimated
separately.
The expectations used in the bias correction, however, are taken under the joint distribution of the observed time and event indicator.
This distribution depends on all causes through $S(t;\theta)$ and, under random censoring, on the censoring-time distribution.

\section{Cox--Snell bias correction}
\label{sec:cs}

In this study, we formulate the Cox--Snell correction for the log-transformed shape and rate parameters,
\begin{equation*}
 \bm\eta
 =
 (\log k_1,\log\alpha_1,\ldots,
  \log k_J,\log\alpha_J)^\top.
\end{equation*}
We subtract the estimated bias on this unconstrained scale and then exponentiate the corrected components to obtain positive shape and rate estimates.
For cause $j$, let
\[
 \bm\eta_j
 =
 (\log k_j,\log\alpha_j)^\top
\]
denote the corresponding two-dimensional parameter block.
The Cox--Snell bias formula requires expectations of derivatives of the log-likelihood. 
Throughout this section, $\E$ denotes expectation under the joint
observed-data distribution at the current event-model parameter value and the specified censoring distribution.
Let $(Y,\bm d)$ denote a generic observation and let $\bm e_q$ denote the $q$th unit vector in $\mathbb{R}^J$. The expectation of a one-observation function $g(Y,\bm d)$ under administrative type-I censoring at $\tau$ is given by 
\begin{equation}
\E\{g(Y,\bm d)\}
=
\sum_{q=1}^J
\int_0^\tau
g(t,\bm e_q)
h_q(t;k_q,\alpha_q)
S(t;\bm\theta)
\dd t
+
g(\tau,\bm 0)S(\tau;\bm\theta).
\label{eq:cr-expectation}
\end{equation}
The integral terms represent observed events from causes
$q=1,\ldots,J$, and the final term represents administrative censoring at $\tau$. Equation~\eqref{eq:cr-expectation} is used below to evaluate the expected derivative cumulants.

More generally, the correction also accommodates independent random right
censoring.
Let $F_C$ denote the distribution of the censoring time and $G_C(t)=\Pr(C>t)$, so that $G_C(t-)=\Pr(C\geq t)$.
If $C$ is independent of the competing event process, then
\begin{align}
\E\{g(Y,\bm d)\}
&=
\sum_{q=1}^J
\int_0^\infty
g(t,\bm e_q)
h_q(t;\bm\theta)
S(t;\bm\theta)
G_C(t-)\dd t
\nonumber\\
&\quad+
\int_{[0,\infty)}
g(c,\bm 0)
S(c;\bm\theta)
\dd F_C(c).
\label{eq:random-censoring-expectation}
\end{align}
The first term represents events observed before censoring and the second term represents censored observations.
Under independent random censoring, we use Equation~\eqref{eq:random-censoring-expectation} to compute the expectations in the same Cox--Snell formula. 
If $C=\tau$ almost surely, then $F_C(t)= \bm 1\{t \geq \tau\}$ and Equation~\eqref{eq:random-censoring-expectation} reduces to the type-I expression in Equation~\eqref{eq:cr-expectation}.

Let $U_r$, $U_{rs}$, and $U_{rst}$ denote first, second, and third derivatives of the full-sample log-likelihood with respect to components of $\bm\eta$.
Define
\begin{equation*}
 \kappa_{rs}=\E(U_{rs}),\qquad
 \kappa_{rst}=\E(U_{rst}),\qquad
 \kappa_{rs,t}=\E(U_{rs}U_t),
\end{equation*}
and let $\bm K=-\{\kappa_{rs}\}$ denote the positive definite expected-information matrix (note that $\bm{K}^{-1}$ exists if $\mathbb{P}(C_i > 0)>0$). $[\bm v]_a$ denotes the $a$th component of a vector $\bm v$ and $[\bm A]_{rs}$ the entry in row $r$ and column $s$.
Under the usual regularity conditions, the leading bias of the $a$th component ($a=1,\dots,2J$)  of the MLE $\bm{\widehat{\eta}}$ of $\bm{\eta}$ is given by  
\begin{equation}
\operatorname{Bias}([\bm{\widehat\eta}]_a)
=
b_a(\bm\eta)+O(n^{-2}),
\qquad
b_a(\bm\eta)
=
\sum_{r=1}^{2J}
\sum_{s=1}^{2J}
\sum_{t=1}^{2J}
K^{ar}K^{st}
\left(
\frac{1}{2}\kappa_{rst}+\kappa_{rs,t}
\right),
\label{eq:cs-bias}
\end{equation}
where $K^{ar}=[\bm K^{-1}]_{ar}$  \citep{cox_general_1968,cordeiro_bias_1994,makalic_maximum_2023}.
With independent observations, the full-sample cumulants are sums of the corresponding one-observation contributions. 
For $\kappa_{rs,t}$, cross-observation terms vanish because each observation’s score has mean zero.
All cumulants refer to the full sample and are of order $O(n)$, whereas $\bm K^{-1}=O(n^{-1})$; hence, the leading bias is  of order $O(n^{-1})$.
Using the positive definite expected-information matrix $\bm K=-\{\kappa_{rs}\}$ does not introduce an additional minus sign in Equation~\eqref{eq:cs-bias}, because the expression contains two inverse-information factors.

Because the log-likelihood in Equation~\eqref{eq:loglik} is additive over causes, cross-cause second derivatives vanish and both $\bm K$ and $\bm K^{-1}$ are block diagonal. 
For a component $a$ belonging to cause $j$, the factor $K^{ar}$ restricts $r$ to the block of cause $j$.
A nonzero $U_{rs}$ then requires $s$ to belong to the same block, and the factor $K^{st}$ consequently restricts $t$ to that block as well.
The same restriction applies to $U_{rst}$. Hence, only indices from the target-cause block contribute to Equation~\eqref{eq:cs-bias}, which justifies the two-dimensional calculation below.
This block reduction does not imply finite-sample independence of the cause-specific estimators.
All event-model expectations depend on every cause through
\[
S(t;\bm\theta)
=
\exp\left\{
-\sum_{m=1}^{J}\alpha_m t^{k_m}
\right\}.
\]
In the following block calculation, $p,q,u\in\{1,2\}$ denote local coordinates within the block of cause $j$. 
Let $\kappa_{pq}^{[j]}$, $\kappa_{pqu}^{[j]}$, and $\kappa_{pq,u}^{[j]}$ denote the corresponding restrictions of the full-sample cumulants to the block of cause $j$. 
For
$u\in\{1,2\}$, define
\begin{equation*}
[\bm A_j^{(u)}]_{pq}
=
\frac{1}{2}\kappa_{pqu}^{[j]}
+
\kappa_{pq,u}^{[j]},
\qquad p,q\in\{1,2\},
\end{equation*}
and set
\[
\bm A_j
=
[\bm A_j^{(1)}\mid\bm A_j^{(2)}].
\]
Using column-major vectorization, the estimated leading bias of
$\widehat{\bm\eta}_j$ is
\begin{equation*}
\widehat{\bm b}_j
=
\widehat{\bm K}_j^{-1}
\widehat{\bm A}_j
\operatorname{vec}
\left(
\widehat{\bm K}_j^{-1}
\right),
\end{equation*}
where $\bm K_j$ is the corresponding $2\times2$ expected-information block for cause $j$.
The plug-in matrices $\widehat{\bm K}_j$ and $\widehat{\bm A}_j$ are obtained by evaluating the event-model quantities and cumulants defining $\bm K_j$ and $\bm A_j$ at the joint MLE.
The expectations are evaluated using Equation~\eqref{eq:cr-expectation} under administrative type-I censoring and Equation~\eqref{eq:random-censoring-expectation} under independent random right censoring.
This is the Cordeiro--Klein matrix representation of the Cox--Snell expansion \citep{cordeiro_bias_1994,makalic_maximum_2023}.

The corrected estimate is finally defined by  
\begin{equation*}
\widehat{\bm\eta}_{j,\mathrm{CS}}
=
\widehat{\bm\eta}_{j}
-
\widehat{\bm b}_j.
\end{equation*}
Thus, the log-shape and log-rate components are corrected jointly as a two-dimensional bias vector.
An analogous joint Cox--Snell correction has been applied to the ordinary two-parameter Weibull model \citep{chen_bias_2017}.
The corresponding original-scale estimates are
\begin{equation*}
\widehat k_{j,\mathrm{CS}}
=
\exp\left(
[\widehat{\bm\eta}_{j,\mathrm{CS}}]_1
\right),
\qquad
\widehat\alpha_{j,\mathrm{CS}}
=
\exp\left(
[\widehat{\bm\eta}_{j,\mathrm{CS}}]_2
\right).
\end{equation*}
Explicit derivatives, cumulant construction, column-major vectorization, numerical integration, and implementation checks are provided in Supplementary Section S1. 
The Cox--Snell correction targets bias in $(\log k_j,\log\alpha_j)$. 
Exponentiation can introduce additional transformation-induced bias on the original parameter scale, which is considered in the following section.

\section{First-order correction for transformation-induced bias}
\label{sec:tb}
Exponentiating the Cox-–Snell-corrected log-parameter estimates preserves positivity but can introduce bias on the original parameter scale. 
For a component $r$ of the log-parameter vector, let 
\begin{equation*}
\theta_r=\exp(\eta_r),
\qquad
\delta_r=\widehat\eta_{r,\mathrm{CS}}-\eta_r.
\end{equation*}
Here, $\delta_r$ denotes the estimation error after Cox–Snell correction.
Under the regularity and moment conditions of the Cox--Snell and delta-method expansions, 
\begin{equation*}
 \E(\delta_r)=O(n^{-2}),
 \qquad
 \E(\delta_r^2)=v_r+o(n^{-1}),
 \qquad
 v_r=[\bm K^{-1}]_{rr}=O(n^{-1}),
\end{equation*}
where $v_r$ is the leading-order variance of the corresponding log-parameter
estimator. Applying the second-order delta method \citep{oehlert_note_nodate} to the exponential
transformation gives

\begin{align}
 \E\{\exp(\widehat\eta_{r,\mathrm{CS}})\}
 &=
 \exp(\eta_r)
 \left[
  1+\E(\delta_r)+\frac{1}{2}\E(\delta_r^2)
 \right]
 +o(n^{-1})
 \nonumber\\
 &=
 \theta_r
 \left(1+\frac{v_r}{2}\right)
 +o(n^{-1}).
 \label{eq:taylor-exp}
\end{align}
Thus, exponentiation introduces the leading transformation-bias term $\theta_rv_r/2=O(n^{-1})$. 
This illustrates the general fact that nonlinear transformations can reintroduce bias \citep{rainey_transformation-induced_2017}.
Equation~\eqref{eq:taylor-exp} therefore gives a leading relative bias of $v_r/2$ after exponentiation. We adjust for this term by dividing the back-transformed estimate by $1+\widehat v_r/2$:
\begin{equation}
 \widehat\theta_{r,\mathrm{CS+TB}}
 =\frac{\exp(\widehat\eta_{r,\mathrm{CS}})}
      {1+\widehat v_r/2},
 \label{eq:tb}
\end{equation}
where $\widehat v_r$ is the corresponding diagonal element of the inverse expected-information matrix evaluated at the MLE. 
Under the usual smoothness and consistency conditions,
\[
 \widehat v_r-v_r=o_p(n^{-1}),
\]
and therefore
\begin{equation*}
 \left(1+\frac{\widehat v_r}{2}\right)^{-1}
 =
 1-\frac{v_r}{2}+o_p(n^{-1}).
\end{equation*}
The plug-in adjustment in Equation~\eqref{eq:tb} is designed to offset the leading transformation-bias term. 
When few events are observed for a cause, the log-parameter variance can be large and higher-order terms may matter. 
The finite-sample performance of CS+TB is therefore evaluated
empirically in the simulation study.

For cause $j$, let
\[
\widehat v_{j,p}
=
[\widehat{\bm K}_j^{-1}]_{pp},
\qquad p\in\{1,2\}.
\]
The resulting estimators are
\begin{align*}
\widehat k_{j,\mathrm{CS+TB}}
&=
\frac{
\exp\left([\widehat{\bm\eta}_{j,\mathrm{CS}}]_1\right)
}{
1+\widehat v_{j,1}/2
},
\\
\widehat\alpha_{j,\mathrm{CS+TB}}
&=
\frac{
\exp\left([\widehat{\bm\eta}_{j,\mathrm{CS}}]_2\right)
}{
1+\widehat v_{j,2}/2
}.
\end{align*}
This procedure differs from that of \citet{makalic_maximum_2023}, who apply the Cox--Snell correction directly in the Weibull shape--scale parametrization $(k,\lambda)$.
Here, the correction is calculated in log-shape and log-rate coordinates $(\log k,\log\alpha)$ and is followed by the transformation-bias adjustment in Equation~\eqref{eq:tb}.
In the supplementary single-outcome study, the direct shape--scale correction of \citet{makalic_maximum_2023} and the proposed CS+TB procedure were evaluated separately using the same simulated data sets.
The resulting estimators are not identical, because analytical bias corrections depend on the chosen parametrization.

Finally, Equation~\eqref{eq:tb} adjusts the back-transformation of $k_j$ and $\alpha_j$ separately rather than directly targeting the cause-specific hazard $h_j(t;k_j,\alpha_j)$ (Eq. \eqref{eq:hazard}).
Parameter and hazard performance are therefore evaluated separately.
The following section formalizes the relationship between the two targets.

\section{First-order relation between parameter and hazard errors}
\label{sec:hazard-error-relation}
For any positive estimate
$(\widehat k_j,\widehat\alpha_j)$ of the parameters for cause $j$, define the log-shape and log-rate errors as
\[
\varepsilon_{k,j}
=
\log(\widehat k_j)-\log(k_j),
\qquad
\varepsilon_{\alpha,j}
=
\log(\widehat\alpha_j)-\log(\alpha_j).
\]
Since $h_j(t)=k_j\alpha_jt^{k_j-1}$, the resulting log-hazard error satisfies the exact identity
\begin{equation*}
\log\frac{\widehat h_j(t)}{h_j(t)}
=
\varepsilon_{\alpha,j}
+
\varepsilon_{k,j}
+
k_j\{\exp(\varepsilon_{k,j})-1\}\log t .
\end{equation*}
For small parameter errors and uniformly over a fixed evaluation interval $[t_l,t_u]$ with $0<t_l<t_u<\infty$,
\begin{equation*}
\frac{\widehat h_j(t)-h_j(t)}{h_j(t)}
=
\varepsilon_{\alpha,j}
+
\{1+k_j\log t\}\varepsilon_{k,j}
+
O\!\left(\|\bm\varepsilon_j\|^2\right),
\end{equation*}
where
$ \bm\varepsilon_j
=
(\varepsilon_{k,j},\varepsilon_{\alpha,j})^\top $
and $t$ denotes the numerical value of time expressed in the fixed time unit used to fit the model.
To first order, the log-rate error contributes a constant term to
the relative hazard error, whereas the contribution of the
log-shape error varies over time through the weight
$1+k_j\log t$.
When the two contributions have opposite signs, they can partially cancel. 
Reducing the magnitude of one parameter error can then weaken this cancellation.
Consequently, smaller componentwise parameter errors do not necessarily imply a smaller integrated hazard error.
In particular, the integrated absolute hazard error satisfies
\begin{equation}
 \operatorname{IAE}_j
 =
 \int_{t_l}^{t_u}
 h_j(t)
 \left|
 \varepsilon_{\alpha,j}
 +(1+k_j\log t)\varepsilon_{k,j}
 \right|\dd t
 +O\!\left(\|\bm\varepsilon_j\|^2\right).
 \label{eq:first-order-iae}
\end{equation}
Thus, IAE depends on the joint, time-dependent contribution of both parameter errors rather than on their marginal magnitudes alone.
Equation~\eqref{eq:first-order-iae} describes the hazard error for a single fitted model. 
In the simulation, we estimate parameter bias by averaging signed errors across replications, whereas we calculate the integrated absolute hazard error for each replication before summarizing it. A reduction in parameter bias can therefore coexist with larger integrated hazard errors.

\section{Simulation study}
\label{sec:crsim}
In a three-cause Weibull competing-risks setting, we evaluated CS on the log-parameter scale and compared MLE, directly back-transformed CS, and CS+TB on the original parameter scale. 
The primary comparison of cause-specific hazard estimates was
between MLE and CS+TB.

\subsection{Design}
We report the design of the simulation study according to the ADEMP framework recommended by \citet{morris_using_2019}.

\paragraph{Aims}
The simulation study addressed three questions: (i) whether the CS correction reduces finite-sample bias in the working coordinates $(\log k_j,\log\alpha_j)$, (ii) whether CS+TB improves estimation on the original parameter scale, and (iii) whether improved parameter estimation translates into more accurate cause-specific hazard estimation.

\paragraph{Data-generating mechanisms}
Data for three competing risks with cause $j\in\{1,2,3\}$ were generated using the cause-specific-hazard-driven algorithm of \cite{beyersmann_simulating_2009}.
For each subject, $E_i\sim\operatorname{Exp}(1)$ was generated, and the event time $T_i$ was obtained by numerically solving
\[
\sum_{j=1}^3 H_j(T_i)=E_i.
\]
Conditional on $T_i=t$, the event type was sampled from a categorical distribution with probabilities
\begin{equation*}
 \Pr(J_i=j\mid T_i=t)
 =
 \frac{h_j(t)}
 {\sum_{\ell=1}^3h_\ell(t)},
 \qquad j\in\{1,2,3\}.
\end{equation*}
Administrative type-I censoring was imposed at $\tau=90$, giving
\begin{equation*}
 Y_i=\min(T_i,\tau),
 \qquad
 d_{ij}
 =
 \mathbf{1}\{T_i\leq\tau,\ J_i=j\},
 \qquad j\in\{1,2,3\},
\end{equation*}
where $\bm d_i=\bm0$ denotes censoring.

The data-generating parameters were based on cause-specific Weibull models fitted to the motivating urology data \citep{mollenhoff_testing_2024} and were expressed in the shape--rate parametrization (see Eq. \eqref{eq:hazard}).
Specifically, we used
\[
 (k_1,k_2,k_3)=(0.894,0.684,1.102)
\]
and
\[
 (\alpha_1,\alpha_2,\alpha_3)
 =(0.001639,0.004098,0.000153).
\]
The parameter values reported here are rounded, however in the simulation we used full-precision values as reported in Supplementary Section S2.1.
We generated 10000 data sets of $n=210$ subjects using a fixed seed.

\paragraph{Estimands}
The scalar estimands were the six original-scale parameters $\{k_j,\alpha_j:j=1,2,3\}$ and their logarithms on the working scale.
The functional estimands were the three cause-specific hazard functions over $0.01\leq t\leq90$.
Although the integrated absolute error remains finite for positive Weibull shape parameters, the lower limit of 0.01 was used to avoid numerical evaluation at the singular boundary $t=0$ when $k_j<1$.

\paragraph{Methods}
We restricted the primary comparison to datasets with at least two observed events per cause.
Each eligible dataset was analysed using MLE, CS, and CS+TB. 
Among the eligible datasets, we retained only replications in which all three estimators met the numerical validity criteria for every cause. 
These criteria are reported in Supplementary Section S1.6. This yielded a common analysis set for the comparisons.
 
CS was evaluated on both the log-parameter and original parameter scales.
The primary original-scale comparison was between MLE and CS+TB, while directly back-transformed CS was reported to show the additional effect of the transformation-bias adjustment.
Hazard performance was compared primarily between MLE and CS+TB. 
The estimators are defined in Sections~\ref{sec:cs} and \ref{sec:tb}.

\paragraph{Performance measures}
For a scalar parameter $\theta$, empirical bias and root mean squared error (RMSE) were
\begin{align*}
 \widehat{\bias}(\widehat\theta)
 &=
 R_v^{-1}\sum_{r=1}^{R_v}
 (\widehat\theta_r-\theta),
 \\
 \widehat{\operatorname{RMSE}}(\widehat\theta)
 &=
 \left\{
 R_v^{-1}\sum_{r=1}^{R_v}
 (\widehat\theta_r-\theta)^2
 \right\}^{1/2},
\end{align*}
where $R_v$ denotes the number of paired-valid replications.
Because the Cox--Snell correction was derived and applied to the log-transformed parameters
$\log(k_j)$ and $\log(\alpha_j)$, we first evaluated whether it reduced bias in these parameters.
The subsequent original-scale results assess the additional effect of nonlinear back-transformation and the TB adjustment.

For cause $j$ in replication $r$, hazard accuracy was measured by the Integrated Absolute Error (IAE)
\begin{equation*}
 \iae_{jr}
 =
 \int_{0.01}^{90}
 \left|
 \widehat h_{jr}(t)-h_j(t)
 \right|
 \dd t.
\end{equation*}
For each cause and method, the mean and median of $\{\iae_{jr}:r=1,\ldots,R_v\}$ were reported.
IAE values were used to compare methods within a cause and were not interpreted as standardized comparisons between causes.
Monte Carlo standard errors (MCSEs) were calculated for empirical bias, RMSE and mean IAE using the formulas provided in Supplementary Section S2.2.
For each parameter, CS+TB was classified as having better bias performance when its absolute empirical bias was smaller than that of MLE. 
CS+TB was considered more accurate in terms of RMSE when its RMSE was smaller than that of MLE.

All calculations throughout the study were performed using full numerical precision.
Numerical values reported in the text, tables, and figures are rounded for presentation.

\subsection{Analysis set}
Of the 10000 simulated datasets, 9157 contained at least two observed events for each cause. 
The remaining 843 datasets were excluded because cause 3 had fewer than two events.
The reported performance results are therefore conditional on this event-count requirement.
Within the retained analysis set, the mean event counts were approximately 17, 17, and 4 for causes 1, 2, and 3, respectively, and the mean number of censored observations was approximately 171.
Thus, cause 3 remained sparse despite the moderate total sample size.

\subsection{Parameter results}
Table~\ref{tab:cr-log-validation} assesses the Cox--Snell bias approximation on the working parameter scale.
``MLE bias from simulation'' is the difference between the mean MLE across replications and the true parameter value.
``Mean Cox--Snell bias estimate'' is the average of the
replication-specific bias estimates used in the correction, and ``CS bias from simulation'' is the residual bias after CS correction.

CS reduced the absolute bias for all six log-parameters.
For five parameters, the residual absolute bias after correction was at most $0.0124$.
For the sparsest rate parameter, $\log \alpha_3$, the absolute bias was also substantially reduced, from $1.7653$ to $0.2130$, although the residual bias was larger than for the other five parameters. 
Thus, CS yielded a smaller absolute log-scale bias than MLE for all parameters in the present simulation scenario. 
Additional simulation examples illustrating the bias-reducing effect of CS are provided in Supplementary Section S3.1.

\begin{table}[!t]
\centering
\scriptsize
\setlength{\tabcolsep}{2.5pt}
\renewcommand{\arraystretch}{1.08}

\caption{Validation of the Cox--Snell bias correction for the log-shape and log-rate parameters. 
Boldface identifies the smaller absolute bias in the comparison between MLE and CS. 
Additional simulation scenarios are reported in Supplementary Section S3.1}
\label{tab:cr-log-validation}
\begin{tabular*}{\textwidth}{
@{\extracolsep{\fill}}
clrrr
@{}
}
\toprule
Cause
& Parameter
& \shortstack{MLE bias\\from simulation}
& \shortstack{Mean Cox--Snell\\bias estimate}
& \shortstack{CS bias\\from simulation}\\
\midrule

\multirow{2}{*}{1}
& $\log(k_1)$
& $0.0325$
& $0.0293$
& $\mathbf{0.0031}$\\

& $\log(\alpha_1)$
& $-0.2909$
& $-0.2785$
& $\mathbf{-0.0124}$\\

\midrule

\multirow{2}{*}{2}
& $\log(k_2)$
& $0.0326$
& $0.0298$
& $\mathbf{0.0028}$\\

& $\log(\alpha_2)$
& $-0.2344$
& $-0.2234$
& $\mathbf{-0.0110}$\\

\midrule

\multirow{2}{*}{3}
& $\log(k_3)$
& $0.1274$
& $0.1284$
& $\mathbf{-0.0010}$\\

& $\log(\alpha_3)$
& $-1.7653$
& $-1.9784$
& $\mathbf{0.2130}$\\

\bottomrule
\end{tabular*}

\end{table}
Table~\ref{tab:cr-parameters} presents the original-scale results. 
CS is included to show the additional effect of the TB adjustment, whereas the primary comparison is between MLE and CS+TB.
Compared with MLE, CS+TB reduced absolute bias for five of the six parameters.
The largest reduction occurred for $k_3$, whose bias decreased from 0.3900 to 0.0490.
The exception was $\alpha_3$. 
Its absolute bias increased from 0.000211 under MLE to 0.000235 under CS+TB, corresponding to approximately 138\% and 153\% of the true value, respectively.
CS+TB yielded lower RMSE than MLE for all three shape parameters and for $\alpha_1$, whereas RMSE was numerically higher for $\alpha_2$ and $\alpha_3$. 
For $\alpha_2$, CS+TB reduced absolute bias but not RMSE, illustrating that bias correction need not improve squared-error performance \citep{mackinnon1998}.

The medians are reported descriptively. 
Although the MLE median was closer to the true value than the CS+TB median for all six parameters, median proximity is not a target of mean-bias correction.

\begin{table}[!t]
\centering
\tiny
\setlength{\tabcolsep}{2.5pt}
\renewcommand{\arraystretch}{1.08}

\caption{Original-scale parameter performance in the three-cause simulation based on $R_v=9157$ paired-valid replications. Parentheses contain Monte Carlo standard errors. 
Boldface identifies the better result in the comparison between MLE and CS+TB: the mean closer to the true value, the smaller absolute
bias, the smaller RMSE, or the median closer to the true value. 
CS is reported for completeness but is not included in the boldface comparison.}
\label{tab:cr-parameters}

\begin{tabular*}{\textwidth}{
@{\extracolsep{\fill}}
llrrrrr
@{}
}
\toprule
Parameter
& Method
& Truth
& Mean
& Bias (MCSE)
& RMSE (MCSE)
& Median\\
\midrule

\multirow{3}{*}{$k_1$}
& MLE
& \multirow{3}{*}{0.894}
& 0.9521
& $0.0581\;(0.00259)$
& $0.2545\;(0.00412)$
& $\mathbf{0.9143}$\\

& CS
&
& 0.9245
& $0.0305\;(0.00250)$
& $0.2413\;(0.00378)$
& 0.8881\\

& CS+TB
&
& $\mathbf{0.8983}$
& $\mathbf{0.0042}\;(0.00242)$
& $\mathbf{0.2319}\;(0.00343)$
& 0.8632\\

\cmidrule(lr){1-7}

\multirow{3}{*}{$\alpha_1$}
& MLE
& \multirow{3}{*}{0.001639}
& 0.001933
& $0.000294\;(1.77\times10^{-5})$
& $0.001718\;(2.66\times10^{-5})$
& $\mathbf{0.001484}$\\

& CS
&
& 0.002415
& $0.000776\;(2.06\times10^{-5})$
& $0.002122\;(3.00\times10^{-5})$
& 0.001930\\

& CS+TB
&
& $\mathbf{0.001767}$
& $\mathbf{0.000127}\;(1.74\times10^{-5})$
& $\mathbf{0.001670}\;(2.67\times10^{-5})$
& 0.001293\\

\midrule

\multirow{3}{*}{$k_2$}
& MLE
& \multirow{3}{*}{0.684}
& 0.7293
& $0.0454\;(0.00201)$
& $0.1977\;(0.00257)$
& $\mathbf{0.6983}$\\

& CS
&
& 0.7078
& $0.0240\;(0.00194)$
& $0.1876\;(0.00236)$
& 0.6783\\

& CS+TB
&
& $\mathbf{0.6873}$
& $\mathbf{0.0035}\;(0.00188)$
& $\mathbf{0.1803}\;(0.00215)$
& 0.6589\\

\cmidrule(lr){1-7}

\multirow{3}{*}{$\alpha_2$}
& MLE
& \multirow{3}{*}{0.004098}
& 0.004390
& $0.000293\;(3.19\times10^{-5})$
& $\mathbf{0.003065}\;(3.17\times10^{-5})$
& $\mathbf{0.003767}$\\

& CS
&
& 0.005278
& $0.001180\;(3.58\times10^{-5})$
& $0.003628\;(3.78\times10^{-5})$
& 0.004664\\

& CS+TB
&
& $\mathbf{0.004235}$
& $\mathbf{0.000137}\;(3.24\times10^{-5})$
& $0.003108\;(3.19\times10^{-5})$
& 0.003573\\

\midrule

\multirow{3}{*}{$k_3$}
& MLE
& \multirow{3}{*}{1.102}
& 1.4918
& $0.3900\;(0.01324)$
& $1.3260\;(0.05500)$
& $\mathbf{1.1927}$\\

& CS
&
& 1.3018
& $0.1999\;(0.01087)$
& $1.0589\;(0.04335)$
& 1.0557\\

& CS+TB
&
& $\mathbf{1.1509}$
& $\mathbf{0.0490}\;(0.00920)$
& $\mathbf{0.8819}\;(0.03488)$
& 0.9448\\

\cmidrule(lr){1-7}

\multirow{3}{*}{$\alpha_3$}
& MLE
& \multirow{3}{*}{0.000153}
& $\mathbf{0.000364}$
& $\mathbf{0.000211}\;(6.15\times10^{-6})$
& $\mathbf{0.000625}\;(1.20\times10^{-5})$
& $\mathbf{0.000109}$\\

& CS
&
& 0.000923
& $0.000770\;(1.23\times10^{-5})$
& $0.001406\;(1.85\times10^{-5})$
& 0.000457\\

& CS+TB
&
& 0.000389
& $0.000235\;(6.90\times10^{-6})$
& $0.000701\;(1.39\times10^{-5})$
& 0.000102\\

\bottomrule
\end{tabular*}
\end{table}

\subsection{Hazard results}
The primary hazard comparison focuses on MLE and the complete CS+TB procedure.
The parameter improvements under CS+TB (Table~\ref{tab:cr-parameters}) did not translate uniformly into improved hazard accuracy (Table~\ref{tab:cr-iae}).
For every cause, mean and median IAE were smaller under MLE. 
CS+TB had a smaller IAE than MLE in 23.5\%, 30.7\%, and 22.1\% of paired-valid replications for causes 1, 2, and 3, respectively.

\begin{table}[!t]
\centering
\small
\setlength{\tabcolsep}{6pt}
\renewcommand{\arraystretch}{1.08}

\caption{Per-replication integrated absolute error (IAE) of the cause-specific hazards in the competing-risks simulation. 
Boldface identifies the smaller mean or median IAE in the comparison between MLE and CS+TB.}
\label{tab:cr-iae}

\begin{tabular*}{\textwidth}{
@{\extracolsep{\fill}}
clrr
@{}
}
\toprule
Cause & Method & Mean IAE (MCSE) & Median IAE\\
\midrule

\multirow{2}{*}{1}
& MLE
& $\mathbf{0.0228}$ (0.00013)
& $\mathbf{0.0209}$\\
& CS+TB
& 0.0332 (0.00017)
& 0.0319\\

\cmidrule(lr){1-4}

\multirow{2}{*}{2}
& MLE
& $\mathbf{0.0224}$ (0.00013)
& $\mathbf{0.0209}$\\
& CS+TB
& 0.0272 (0.00015)
& 0.0256\\

\cmidrule(lr){1-4}

\multirow{2}{*}{3}
& MLE
& $\mathbf{0.0108}$ (0.00007)
& $\mathbf{0.0103}$\\
& CS+TB
& 0.0152 (0.00011)
& 0.0159\\

\bottomrule
\end{tabular*}
\end{table}
Directly back-transformed CS hazards were also examined but are not included in Table~\ref{tab:cr-iae}. Their IAE was highly unstable for the sparse third cause because a small number of replications produced extreme estimates.
Detailed CS results are reported in Supplementary Section S3.3.

Figure~\ref{fig:cr-hazards} displays the true and mean estimated cause-specific hazard curves together with empirical pointwise quantile bands. 
Consistent with the higher mean and median IAE under CS+TB in Table~\ref{tab:cr-iae}, the mean CS+TB hazards were not uniformly closer to the truth than the MLE hazards.

\begin{figure}[!t]
\centering
\includegraphics[width=\textwidth]{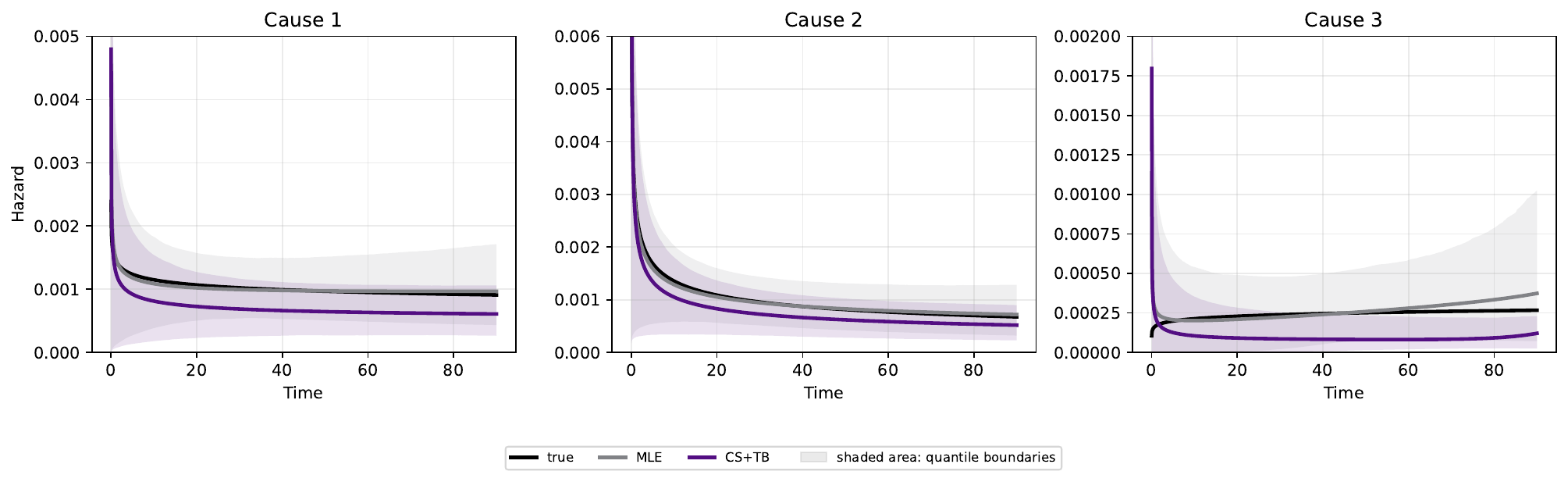}
\caption{True and mean estimated cause-specific hazards in the competing-risks simulation.
Each panel represents one cause and shows the true hazard together with the mean hazards obtained from MLE and CS+TB across valid replications. 
Shaded regions represent the corresponding empirical pointwise 2.5\% and 97.5\% quantiles. 
}
\label{fig:cr-hazards}
\end{figure}

\subsection{Paired parameter--hazard comparison}
\label{sec:cr-paired-performance}
In the primary simulation, CS+TB yielded higher mean and median
hazard IAE than MLE for all three causes (Table~\ref{tab:cr-iae}). 
These aggregate comparisons do not reveal
whether parameter and hazard improvements occurred in the same
replications.
We therefore examined their relationship at the
replication level.
Within each paired-valid replication, a parameter was classified as improved if its absolute error was smaller for CS+TB than for MLE.
When $k_j$ and $\alpha_j$ were considered separately, parameter improvement was accompanied by a smaller hazard IAE in only 20.8\%--38.9\% of cases (Table~\ref{tab:cr-paired-performance}). 
When both parameters improved simultaneously, the corresponding proportions were 99.3\%, 100.0\%, and 8.0\% for causes 1, 2, and 3, respectively. 
Thus, only for cause 2 did improvement of both parameters always coincide with improved hazard estimation.
\begin{table}[!t]
\centering
\small
\setlength{\tabcolsep}{6pt}
\renewcommand{\arraystretch}{1.08} 

\caption{Comparison of CS+TB and MLE based on $9157$ common valid replications. 
A parameter condition was met when CS+TB had a smaller absolute deviation from the true parameter value than MLE.
The third column gives the percentage of all valid replications satisfying the specified condition.
``Both parameters improved'' means that this condition was satisfied simultaneously for $k_j$ and $\alpha_j$.
The final column gives the percentage with a smaller hazard IAE among the replications satisfying the corresponding parameter condition.}
\label{tab:cr-paired-performance}

\begin{tabular*}{\textwidth}{
@{\extracolsep{\fill}}
clrr
@{}
}
\toprule
Cause
& Parameter condition
& \shortstack{Condition met\\(\% of all replications)}
& \shortstack{Smaller IAE given\\condition (\%)}\\
\midrule

\multirow{3}{*}{1}
& $k_1$ improved             & 48.8 & 25.2\\
& $\alpha_1$ improved        & 43.0 & 29.5\\
& Both parameters improved   & 1.5  & 99.3\\

\midrule

\multirow{3}{*}{2}
& $k_2$ improved             & 48.7 & 37.2\\
& $\alpha_2$ improved        & 38.0 & 38.9\\
& Both parameters improved   & 2.5  & 100.0\\

\midrule

\multirow{3}{*}{3}
& $k_3$ improved             & 47.5 & 20.8\\
& $\alpha_3$ improved        & 49.7 & 27.0\\
& Both parameters improved   & 20.0 & 8.0\\

\bottomrule
\end{tabular*}
\end{table}
These results show that smaller absolute parameter errors within an individual replication do not necessarily translate into a smaller hazard IAE. Moreover, even when CS+TB reduced the absolute errors of both parameters within the same replication, the hazard IAE was not always smaller.

Further replication-level diagnostics of the relationship among signed MLE error, the relative absolute parameter error of CS+TB versus MLE, and
hazard performance are provided in Supplementary Section S3.4, particularly in Figure S1.

\subsection{Comparison with the single-outcome setting}
The divergence between parameter and hazard performance was not solely attributable to the competing-risks structure.
In a supporting reproduction of the type-I-censored single-outcome Weibull scenario studied by \cite{makalic_maximum_2023}, direct shape--scale Cox--Snell correction reduced the shape-parameter bias and mean squared error (MSE) but increased both mean and median hazard IAE. 
We additionally evaluated the proposed CS+TB procedure in the same scenario. 
CS+TB reduced the absolute bias and RMSE of both the shape and rate parameters. 
However, its mean hazard IAE was only slightly smaller than that of MLE, whereas its median IAE was larger.
Thus, the parameter improvements did not translate uniformly into improved hazard estimation.
Full results are provided in Supplementary Section S4.

\section{Urology data application}
\label{sec:application}
We applied MLE and CS+TB to the motivating urology data analysed by \cite{mollenhoff_testing_2024}. 
The data included 210 patients who underwent prostate surgery, with 17, 16, and 4 readmissions attributed to causes 1, 2, and 3, respectively.
The remaining 173 patients were administratively censored at 90 days.
We fitted the same Weibull shape--rate model and applied the same correction procedure as in the simulation study.
Because the true parameters and hazard functions are unknown, the results are interpreted descriptively rather than as evidence of bias reduction.
\begin{table}[!t]
\centering
\small
\setlength{\tabcolsep}{5pt}
\renewcommand{\arraystretch}{1.08}

\caption{Weibull shape ($k$) and rate ($\alpha$) estimates for the three causes in the urology data application, comparing MLE with CS+TB-corrected estimates.}
\label{tab:urology-parameters}

\begin{tabular*}{\textwidth}{
@{\extracolsep{\fill}}
clrr
@{}
}
\toprule
Cause & Parameter & MLE & CS+TB\\
\midrule

\multirow{2}{*}{1}
& $k_1$
& 0.894453
& 0.846886\\
& $\alpha_1$
& 0.00163456
& 0.00142986\\

\midrule

\multirow{2}{*}{2}
& $k_2$
& 0.640385
& 0.603984\\
& $\alpha_2$
& 0.00472586
& 0.00453690\\

\midrule

\multirow{2}{*}{3}
& $k_3$
& 1.102291
& 0.880579\\
& $\alpha_3$
& 0.000152863
& 0.000137494\\

\bottomrule
\end{tabular*}
\end{table}
CS+TB shifted all six parameter estimates downward relative to MLE.
In the primary simulation, MLE overestimated all six parameters on average, so these downward shifts were in the direction that would counter the observed simulation biases.
Because the true parameters are unknown, this comparison remains descriptive.

\begin{figure}[!t]
\centering
\includegraphics[width=\textwidth]{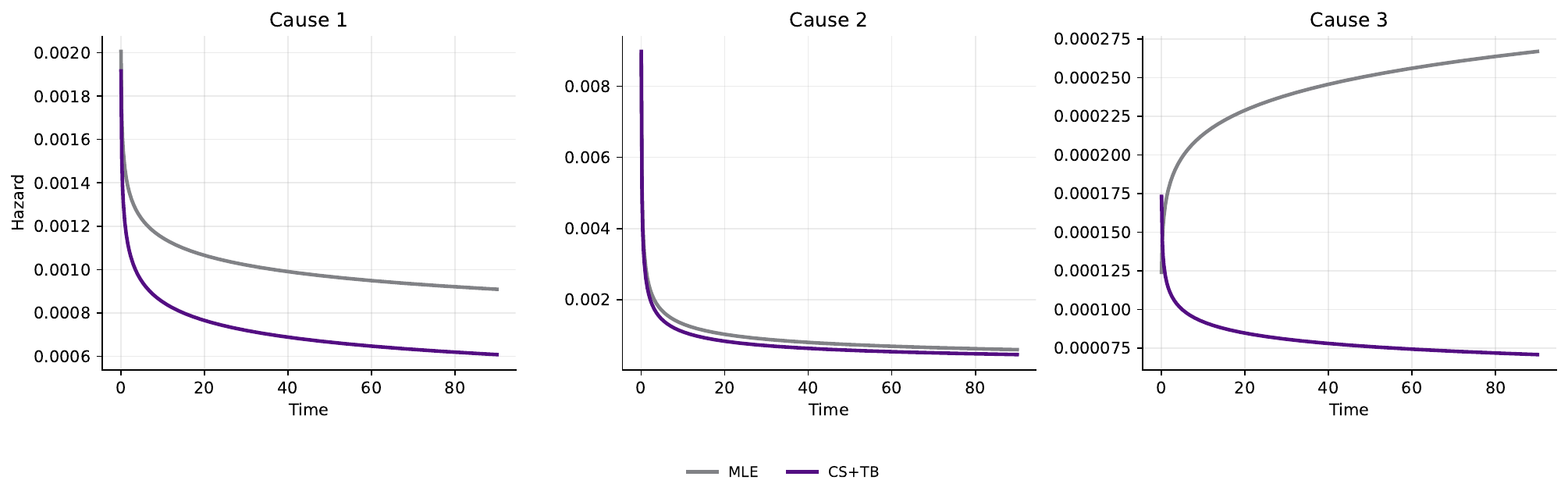}
\caption{Cause-specific Weibull hazard functions fitted to the urology data using MLE and CS+TB. Time is measured in days.}
\label{fig:urology-hazards}
\end{figure}

Figure~\ref{fig:urology-hazards} compares the cause-specific hazard functions obtained from MLE and CS+TB.
It illustrates how the parameter corrections affect the fitted hazards but does not indicate which estimator is more accurate.

\section{WIHS subsampling study}
\label{sec:wihs}
To complement the single-dataset urology application with an assessment across repeated small samples, we conducted a subsampling study using data from the WIHS.
Whereas the urology application compares the estimates obtained from one sparse dataset, the larger WIHS dataset permits repeated stratified subsampling and thus a descriptive evaluation of the methods across multiple small samples.

The WIHS was established in 1993 at six US sites \citep{lau_competing_2009}.
The analysis included 1164 women who were alive, HIV-positive, and free of clinical AIDS at baseline on December 6, 1995. The competing events were initiation of highly active antiretroviral therapy before AIDS or death (cause 1) and AIDS
diagnosis or death before treatment initiation (cause 2) \citep{grambauer_incidence_2010}. Follow-up ended at the first competing event, the last observed follow-up, or the administrative study end on September 28, 2006. 
The data included 679 cause-1 events (58.3\%), 359 cause-2 events (30.8\%), and 126 censored observations (10.8\%). 
Thus, the full-data fits were informed by 1038 observed events and a comparatively low proportion of censoring.
Because the true parameters are unknown, the full-data MLEs were used as pragmatic references for the subsampling comparisons rather than as known true values.

We generated 100 stratified subsamples for each of the sample sizes $n=20$ and $n=30$, for comparison.
Sampling was stratified by event and censoring status so that the full-data status proportions were preserved as closely as permitted by integer sample counts.
Within each subsample, individuals were drawn without replacement from the corresponding status stratum.
Different subsamples were generated separately and could contain some of the same individuals.
Each subsample of size $n=20$ contained 12 cause-1 events, six cause-2 events, and two censored observations. Each subsample of size $n=30$ contained 18 cause-1 events, nine cause-2 events, and three censored observations. 
The WIHS subsamples therefore contained small cause-specific event counts, particularly for cause 2, but not the extreme sparsity observed for cause 3 in the simulation study.
All 200 subsamples yielded valid estimates under MLE and CS+TB for both causes. 
Because the stratified subsampling design fixed the event and censoring counts, the results are conditional on these compositions and do not constitute a direct validation of the
unconditional random-censoring formulation in Equation~\eqref{eq:random-censoring-expectation}.

To account for the varying censoring times in the WIHS data, the censoring-time distribution was estimated from the complete data using the reverse Kaplan--Meier estimator \citep{kaplan_nonparametric_1958, schemper_note_1996}.
Censoring observations were treated as events, whereas observed events of either competing cause were treated as censored observations for estimation of the censoring distribution.
The resulting discrete working distribution comprised 114 support points up to $\tau=\max_iY_i=10.8145$ years. 
The MLEs themselves were calculated directly from the observed individual follow-up times and event indicators. 
For the CS+TB correction, the required expectations were evaluated using the independent-censoring formulation in Equation~\eqref{eq:random-censoring-expectation}, with the reverse Kaplan--Meier estimate treated as a fixed plug-in censoring distribution.
Further details are provided in Supplementary Section S5.1.

Table~\ref{tab:wihs-parameters} reports the method-specific mean estimates and highlights the closer estimate in the pairwise comparison between MLE and CS+TB.
\begin{table}[!t]
\centering
\scriptsize
\setlength{\tabcolsep}{1pt}

\caption{WIHS parameter-reference comparison based on 100 stratified subsamples for each sample size. 
Boldface identifies, in the pairwise comparison between MLE and CS+TB, the method-specific mean with the smaller absolute deviation from the full-data MLE reference.}
\label{tab:wihs-parameters}
\begin{tabular*}{\textwidth}{
@{\extracolsep{\fill}}
cclrrr
@{}
}
\toprule
$n$
& Cause
& Parameter
& Reference
& MLE mean
& CS+TB mean\\
\midrule

\multirow{4}{*}{20}
& \multirow{2}{*}{1}
& $k_1$
& 1.1559
& 1.2324
& \textbf{1.1404}\\

&
&
$\alpha_1$
& 0.1539
& 0.1490
& \textbf{0.1510}\\

\cmidrule(lr){2-6}

&
\multirow{2}{*}{2}
& $k_2$
& 0.8278
& 0.9299
& \textbf{0.8259}\\

&
&
$\alpha_2$
& 0.1319
& 0.1196
& \textbf{0.1250}\\

\midrule

\multirow{4}{*}{30}
& \multirow{2}{*}{1}
& $k_1$
& 1.1559
& 1.2063
& \textbf{1.1459}\\

&
&
$\alpha_1$
& 0.1539
& 0.1522
& \textbf{0.1533}\\

\cmidrule(lr){2-6}

&
\multirow{2}{*}{2}
& $k_2$
& 0.8278
& 0.8718
& \textbf{0.8053}\\

&
&
$\alpha_2$
& 0.1319
& 0.1270
& \textbf{0.1306}\\

\bottomrule
\end{tabular*}
\end{table}
The mean CS+TB estimate was closer to the full-data MLE reference than the mean subsample MLE estimate in all eight parameter-by-sample-size comparisons. 
At the individual-subsample level, CS+TB was closer to the full-data reference in only 49\%--55\% of subsamples. 
Moreover, its reference RMSE was smaller than that of MLE for all four shape-parameter comparisons but slightly larger for all four rate-parameter comparisons. 
Thus, closer mean estimates did not imply uniformly improved subsample-level parameter accuracy.

For subsample $r$, cause $j$, and method $m$, functional deviation from the corresponding full-data MLE reference hazard was measured by
\begin{equation*}
 \operatorname{IAE}_{rjm}^{\mathrm{ref}}
 =
 \int_{0.01}^{10.8145}
 \left|
  \widehat h_{rjm}(t)
  -
  \widehat h_{j,\mathrm{full,MLE}}(t)
 \right|
 \dd t,
\end{equation*}
where time was measured in years.
The integral was calculated separately for each subsample before the resulting reference IAEs were summarized across subsamples.
Thus, the mean reference IAE is the mean of the subsample-specific integrated errors and not the integrated error of a pointwise mean hazard
curve.

Table~\ref{tab:wihs-iae} reports the mean and median subsample-specific reference IAE for each method.
\begin{table}[!t]
\centering
\small
\setlength{\tabcolsep}{5pt}
\renewcommand{\arraystretch}{1.08}

\caption{Subsample-specific integrated absolute error relative to the full-data MLE reference hazard. 
The mean and median summarize the distribution of the reference IAE across the 100 stratified subsamples.
Smaller values indicate greater proximity to the full-data reference hazard, not necessarily to the unknown true hazard. 
Boldface identifies the smaller mean or median IAE in the comparison between MLE and CS+TB.}
\label{tab:wihs-iae}
\begin{tabular*}{\textwidth}{
@{\extracolsep{\fill}}
cclrr
@{}
}
\toprule
$n$
& Cause
& Method
& Mean IAE
& Median IAE\\
\midrule

\multirow{4}{*}{20}
& \multirow{2}{*}{1}
& MLE
& 0.7488
& \textbf{0.3707}\\

&
& CS+TB
& \textbf{0.6594}
& 0.5654\\

\cmidrule(lr){2-5}

&
\multirow{2}{*}{2}
& MLE
& 0.3295
& \textbf{0.2104}\\

&
& CS+TB
& \textbf{0.2791}
& 0.2276\\

\midrule

\multirow{4}{*}{30}
& \multirow{2}{*}{1}
& MLE
& 0.5254
& \textbf{0.4101}\\

&
& CS+TB
& \textbf{0.4373}
& 0.4231\\

\cmidrule(lr){2-5}

&
\multirow{2}{*}{2}
& MLE
& 0.2715
& \textbf{0.2086}\\

&
& CS+TB
& \textbf{0.2467}
& 0.2233\\

\bottomrule
\end{tabular*}
\end{table}
CS+TB had the smallest mean reference IAE in all four cause-by-sample-size comparisons.
In contrast, its median reference IAE was larger than that of MLE in all four comparisons.
The smaller mean but larger median reference IAE shows that the comparison between MLE and CS+TB depends on the chosen summary measure.

\begin{figure}[!t]
\centering

\begin{minipage}{\textwidth}
\centering
\includegraphics[width=0.99\textwidth]
{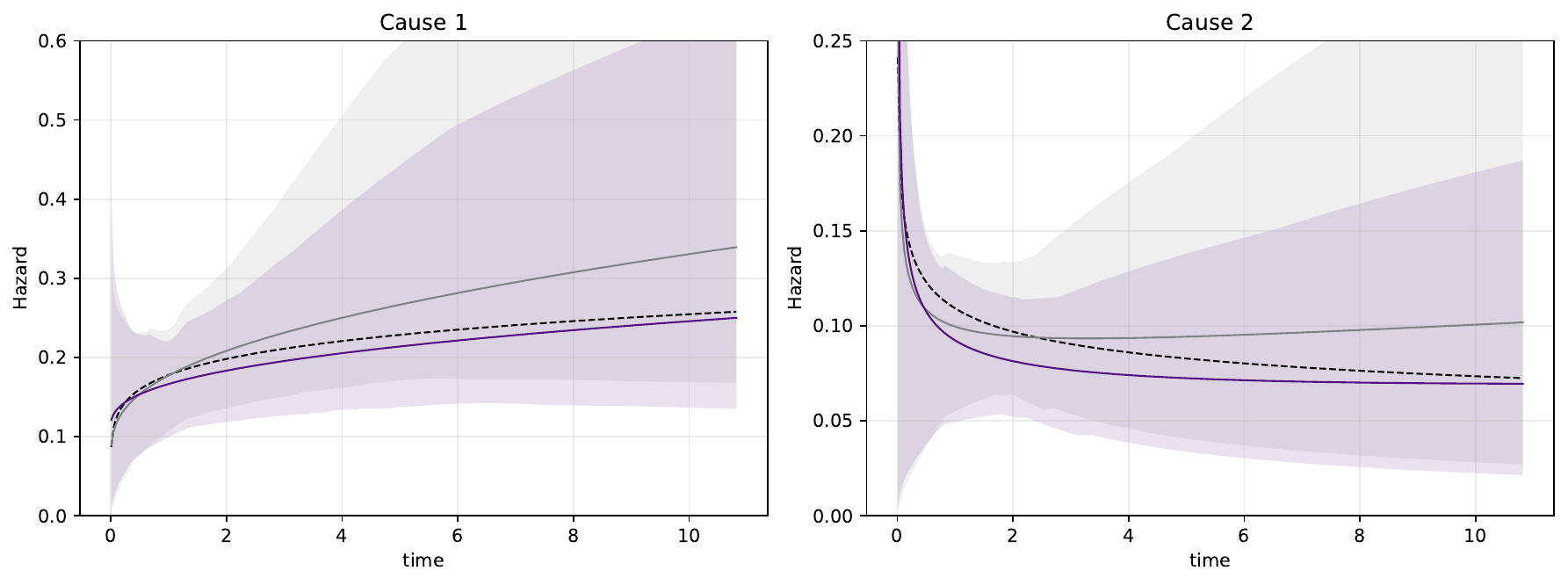
}\\[-0.1em]
\textbf{(a)} $n=20$
\end{minipage}
\vspace{0.1em}

\begin{minipage}{\textwidth}
\centering
\includegraphics[width=0.99\textwidth]
{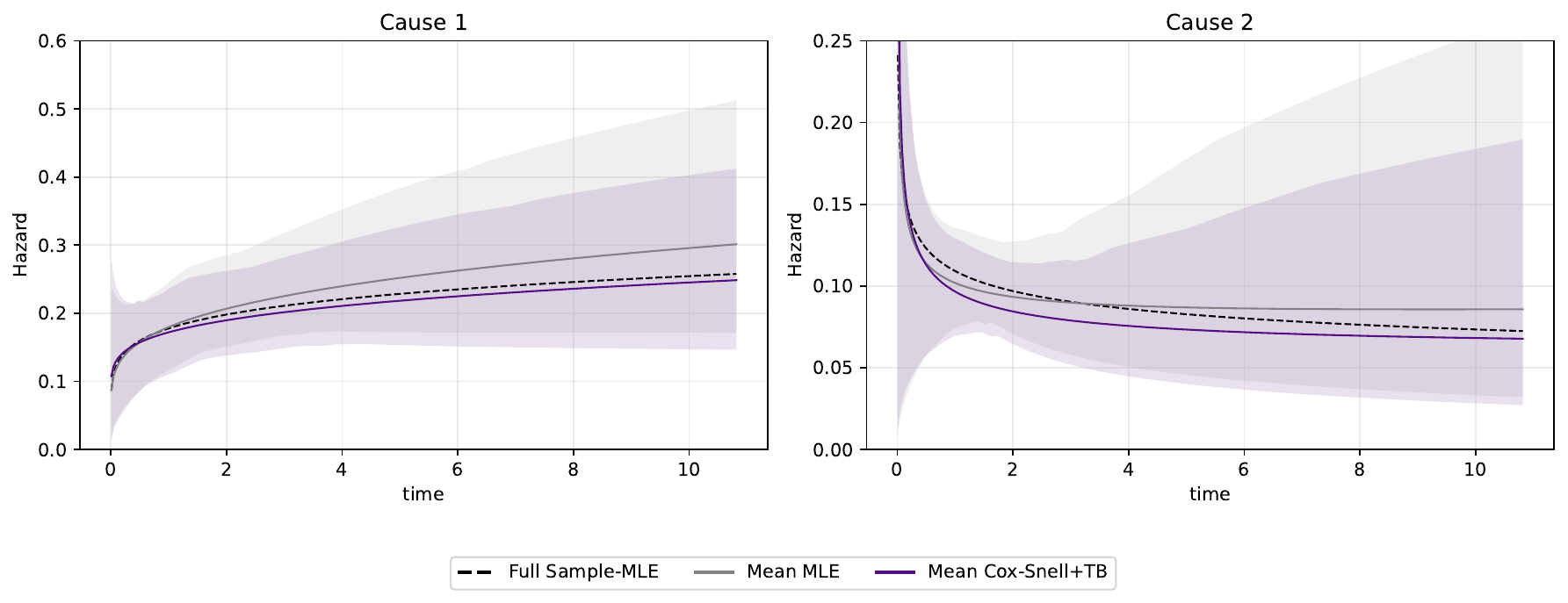}\\[-0.2em]
\textbf{(b)} $n=30$
\end{minipage}

\caption{Full-data MLE reference hazards, pointwise mean subsample hazards,
and empirical 2.5\%--97.5\% pointwise quantiles across the 100 stratified WIHS subsamples generated with start seed 1000.
The pointwise quantile bands describe variation under the specified subsampling procedure and should not be interpreted as population-level
confidence bands.}
\label{fig:wihs-hazards}
\end{figure}

Figure~\ref{fig:wihs-hazards} displays the full-data MLE reference hazards, the pointwise mean subsample hazards, and empirical pointwise quantile bands.
The quantile bands describe variation across the 100 generated subsamples.

\vspace{-1.1em}

\section{Discussion}
When few events are observed for a particular cause, maximum
likelihood estimates of the Weibull parameters can be biased even in moderately sized cohorts. 
To address this problem, we developed
a Cox--Snell correction for right-censored Weibull competing risks models with cause-specific shape parameters. 
The correction operates on the log-shape and log-rate scale and is combined with a first-order adjustment designed to offset the leading transformation bias introduced by exponentiation. 
The resulting CS+TB procedure targets bias on the original parameter scale while preserving positive estimates.
However, its effect on the estimated hazards depends on how shape and rate errors combine over time. 
This motivates a separate assessment of hazard accuracy.

The correction improved parameter estimation, although its performance was not uniform.
CS reduced the leading bias of all six log-parameters in the primary simulation.
On the original parameter scale, CS+TB reduced absolute bias for five of the six parameters and RMSE for four of the six parameters.
These parameter improvements did not translate into improved hazard accuracy.
MLE had smaller mean and median hazard IAE for all three causes.
A similar pattern was observed in the supplementary single-outcome study.
For both the reproduced direct shape--scale correction and the proposed CS+TB procedure, the improvements in parameter performance were not reflected to the same extent in hazard IAE.
The first-order relation helps to explain this divergence. 
Because the log-shape error enters the relative hazard error through the time-dependent weight $1+k_j\log t$, hazard error depends on the joint, time-dependent combination of the shape and rate errors rather than on their separate biases.
Moreover, empirical bias is a signed average, whereas IAE is based on replication-specific absolute hazard errors.

The applied analyses complemented the simulation. 
In the urology data, CS+TB shifted all six estimates in the direction that would counter the positive average MLE biases observed in the simulation.
However, because the true values are unknown, we cannot determine whether these changes improved accuracy.
Because the true WIHS parameters are also unknown, MLEs from the complete data were used as pragmatic references for estimates obtained from repeated small, stratified subsamples.
Mean CS+TB estimates were closer to the parameter references in all eight parameter comparisons.
In all four hazard comparisons, mean reference IAE was smaller under CS+TB, whereas median reference IAE was smaller under MLE.
The WIHS corrections used a censoring-time distribution estimated from the full data and treated as fixed across all subsamples.

The results should be interpreted within the scope of the study.
The primary simulation and the two larger-sample scenarios used the same three-cause Weibull parameter configuration and administrative type-I censoring, while varying the sample size.
Its parameter values were derived from the routine-care data analysed by \cite{mollenhoff_testing_2024}. 
Moreover, the reported performance is conditional on the prespecified requirement of at least two observed events per cause, and hazard accuracy was evaluated over a fixed interval, so the conclusions could depend on the choice of this interval.
The Jupyter notebook available in the GitHub repository listed in the Code Availability section allows users to study the correction under other parameter values, event frequencies, sample sizes, and censoring settings.

A natural extension of the parameter-level correction is a
parametric bootstrap refinement. Datasets would be simulated from the model with the CS+TB estimates plugged in as parameter values and the same censoring mechanism as in the observed data. 
The full estimation and correction procedure would be applied to each simulated dataset, and the means of the resulting estimates would be compared with the CS+TB estimates used for simulation.
Multiplying each original CS+TB estimate by the ratio of this
estimate to its bootstrap mean could further reduce the bias
remaining after the leading-order correction while preserving
positive estimates. 
Such a refinement could address residual higher-order bias not removed by the first-order Cox--Snell correction. Its finite-sample behavior, however, is not obvious.
For causes with very few events, bootstrap estimates can be heavy-tailed, some simulated datasets may violate the requirement of at least two events per cause, and the analysis-set conditioning would need to be mirrored for the correction to remain stable.
Moreover, like CS+TB itself, the refinement targets parameter bias rather than hazard accuracy and may increase estimator variance, so it would not by itself resolve the parameter--hazard divergence documented here. 

The findings emphasize that the target of inference should guide the construction and evaluation of a bias correction. 
The proposed CS+TB procedure targets the mean bias of the shape and rate estimators, but reductions in these parameter-level biases do not necessarily reduce error in the resulting hazard function.
When the hazard is the primary estimand, future work should develop and evaluate corrections designed specifically to improve hazard estimation rather than relying only on parameter-level bias correction.
Until such corrections are available, our results suggest a target-dependent recommendation. 
When the shape and rate parameters themselves are of interest, CS+TB remains a reasonable option. 
In the primary competing-risks simulation, MLE performed better under both summaries of integrated absolute hazard error.
The single-outcome and WIHS analyses showed that the ranking could differ between mean and median error. 
When the cause-specific hazard is the target of inference, bias corrections should therefore be evaluated directly on the hazard scale using an error measure that reflects the application.

\section{Conclusion}
We derived a Cox--Snell bias correction for Weibull competing-risks models in the shape--rate parametrization and combined it with a first-order adjustment for transformation bias.
In the primary simulation, CS reduced the absolute empirical bias of all six log-parameters, while CS+TB reduced absolute empirical bias for five of the six original-scale parameters and RMSE for four parameters.
Nevertheless, MLE had smaller mean and median hazard IAE for all three causes.
Because hazard error depends jointly and nonlinearly on shape and rate errors, improved parameter estimation does not guarantee improved hazard estimation.
These findings motivate the development and evaluation of corrections that directly target the hazard when the hazard function is the primary estimand.

\section*{Supplementary information}
The Supplementary Information contains detailed derivations and numerical implementation of the Cox--Snell correction (Section S1), supplementary simulation methods (Section S2), additional competing-risks simulation scenarios, including a constant-hazard reference case and parameter--hazard diagnostics (Section S3), the single-outcome reproduction study (Section S4) and further methods and results for the WIHS subsampling study (Section S5).

\section*{Declarations}

\subsection*{Acknowledgments}
We thank Anika Schlosser for helpful discussions about her master's thesis.

\subsection*{Funding}
This work has been funded in part by the Deutsche Forschungsgemeinschaft (DFG, German Research Foundation) – Project-ID 499552394 – SFB 1597 (https://www.dfg.de/en). 
The funding agreement ensured the authors’ independence in designing the study, collecting, analyzing, and interpreting the data, writing of the manuscript, and in the decision to submit the manuscript for publication.

\subsection*{Conflict of Interest}
The authors declare no conflicts of interest.

\subsection*{Ethics Statement}
The urological application is based on a secondary analysis of previously collected, anonymized patient data. No new data were collected for the present study. \\
The WIHS analysis is based on previously collected data. 
Ethical approval and informed consent for the original WIHS study were obtained as described by \cite{lau_competing_2009}.

\subsection*{Data Availability Statement}
The urological prostate cancer dataset used in the application example cannot be shared due to privacy and ethical restrictions. \\
The WIHS data analysed in this study are publicly available in the Web Supplement to the article by \cite{lau_competing_2009}.

\subsection*{Code availability} 
The code used in the simulation study (Section 6) is available in the \href{https://github.com/paulastaudt/BiasCorrectionWeibullCompetingRisksModels} {GitHub repository}.
In addition to reproducing the reported results, the repository allows users to conduct their own Weibull competing-risks simulations and explore the Cox--Snell and CS+TB corrections under different parameter and censoring settings.

\subsection*{Author contributions}
P.S. developed the methods, implemented the software, performed the statistical analyses, prepared the figures and tables, and drafted the manuscript. L.B. assisted with the software implementation. Z.K.L. helped develop the methodology. H.D. provided mathematical expertise for the development of the methods. J.H. advised on the methodological approach and the interpretation of the results. N.B. conceived the study, led its design and methodological direction, secured funding and data, and supervised all stages of the project. All authors critically revised the manuscript and read and approved the final version.

\subsection*{Declaration of generative AI use}
The authors used generative AI tools to improve the language, readability, and structure of the manuscript and to support code development and debugging. After using these tools, the authors reviewed and edited the content as needed and take full responsibility for the content of the published article.

\bibliographystyle{bimj}
\bibliography{references_manuell}

@article{firth_bias_1993,
	title = {Bias reduction of maximum likelihood estimates},
	volume = {80},
	issn = {0006-3444, 1464-3510},
	doi = {10.1093/biomet/80.1.27},
	language = {en},
	number = {1},
	journal = {Biometrika},
	author = {Firth, David},
	year = {1993},
	pages = {27--38},
}

@article{grambauer_incidence_2010,
	title = {Incidence {Densities} in a {Competing} {Events} {Analysis}},
	volume = {172},
	issn = {0002-9262, 1476-6256},
	doi = {10.1093/aje/kwq246},
	language = {en},
	number = {9},
	journal = {American Journal of Epidemiology},
	author = {Grambauer, N. and Schumacher, M. and Dettenkofer, M. and Beyersmann, J.},
	month = nov,
	year = {2010},
	pages = {1077--1084},
}

@article{makalic_maximum_2023,
	title = {Maximum likelihood estimation of the {Weibull} distribution with reduced bias},
	volume = {33},
	issn = {0960-3174, 1573-1375},
	doi = {10.1007/s11222-023-10236-0},
	language = {en},
	number = {3},

	journal = {Statistics and Computing},
	author = {Makalic, Enes and Schmidt, Daniel F.},
	month = jun,
	year = {2023},
	pages = {69},
}

@article{mollenhoff_testing_2024,
	title = {Testing {Similarity} of {Parametric} {Competing} {Risks} {Models} for {Identifying} {Potentially} {Similar} {Pathways} in {Healthcare}},
	volume = {43},
	issn = {0277-6715, 1097-0258},
	doi = {10.1002/sim.10243},
	language = {en},
	number = {28},

	journal = {Statistics in Medicine},
	author = {Möllenhoff, Kathrin and Binder, Nadine and Dette, Holger},
	month = dec,
	year = {2024},
	pages = {5316--5330},
}

@article{oehlert_note_nodate,
  author  = {Oehlert, Gary W.},
  title   = {A Note on the Delta Method},
  journal = {The American Statistician},
  year    = {1992},
  volume  = {46},
  number  = {1},
  pages   = {27--29},
  doi     = {10.1080/00031305.1992.10475842}
}

@article{rainey_transformation-induced_2017,
	title = {Transformation-{Induced} {Bias}: {Unbiased} {Coefficients} {Do} {Not} {Imply} {Unbiased} {Quantities} of {Interest}},
	volume = {25},
	copyright = {https://www.cambridge.org/core/terms},
	issn = {1047-1987, 1476-4989},
	shorttitle = {Transformation-{Induced} {Bias}},
	doi = {10.1017/pan.2017.11},
	language = {en},
	number = {3},

	journal = {Political Analysis},
	author = {Rainey, Carlisle},
	month = jul,
	year = {2017},
	pages = {402--409},
}

@article{menezes_bias-corrected_2021,
	title = {Bias-{Corrected} {Maximum} {Likelihood} {Estimators} of the {Parameters} of the {Unit}-{Weibull} {Distribution}},
	volume = {50},
    doi= {10.17713/ajs.v50i3.1023},
	copyright = {https://creativecommons.org/licenses/by/3.0/},
	issn = {1026-597X},
	language = {en},
	number = {3},

	journal = {Austrian Journal of Statistics},
	author = {Menezes, Andre and Mazucheli, Josmar and Alqallaf, F. and Ghitany, M. E.},
	month = jul,
	year = {2021},
	pages = {41--53},
}

@book{aalen_survival_2008,
	address = {New York, NY},
	series = {Statistics for {Biology} and {Health}},
	title = {Survival and {Event} {History} {Analysis}},
	copyright = {http://www.springer.com/tdm},
	isbn = {978-0-387-20287-7 978-0-387-68560-1},
	doi = {10.1007/978-0-387-68560-1},
	language = {en},

	publisher = {Springer New York},
	author = {Aalen, Odd O. and Borgan, {\O}rnulf and Gjessing, Håkon K.},
	year = {2008},
}

@article{andersen_multi-state_2002,
	title = {Multi-state models for event history analysis},
	volume = {11},
	copyright = {https://journals.sagepub.com/page/policies/text-and-data-mining-license},
	issn = {0962-2802, 1477-0334},
	doi = {10.1191/0962280202SM276ra},
	language = {en},
	number = {2},

	journal = {Statistical Methods in Medical Research},
	author = {Andersen, Per Kragh and Keiding, Niels},
	month = apr,
	year = {2002},
	pages = {91--115},
}

@book{beyersmann_competing_2012,
	address = {New York, NY},
	title = {Competing {Risks} and {Multistate} {Models} with {R}},
	copyright = {https://www.springernature.com/gp/researchers/text-and-data-mining},
	isbn = {978-1-4614-2034-7 978-1-4614-2035-4},
	doi = {10.1007/978-1-4614-2035-4},
	language = {en},

	publisher = {Springer New York},
	author = {Beyersmann, Jan and Allignol, Arthur and Schumacher, Martin},
	year = {2012},
}

@article{binder_similarity_2022,
	title = {Similarity of competing risks models with constant intensities in an application to clinical healthcare pathways involving prostate cancer surgery},
	volume = {41},
	issn = {0277-6715, 1097-0258},
	doi = {10.1002/sim.9481},
	language = {en},
	number = {19},

	journal = {Statistics in Medicine},
	author = {Binder, Nadine and Möllenhoff, Kathrin and Sigle, August and Dette, Holger},
	month = aug,
	year = {2022},
	pages = {3804--3819},
}

@article{cox_general_1968,
	title = {A {General} {Definition} of {Residuals}},
	volume = {30},
	copyright = {https://academic.oup.com/journals/pages/open\_access/funder\_policies/chorus/standard\_publication\_model},
	issn = {1369-7412, 1467-9868},
	doi = {10.1111/j.2517-6161.1968.tb00724.x},
	language = {en},
	number = {2},

	journal = {Journal of the Royal Statistical Society Series B: Statistical Methodology},
	author = {Cox, D. R. and Snell, E. J.},
	month = jul,
	year = {1968},
	pages = {248--265},
}

@article{chen_bias_2017,
	title = {On the {Bias} of the {Maximum} {Likelihood} {Estimators} of {Parameters} of the {Weibull} {Distribution}},
	volume = {22},
	issn = {2297-8747},
	doi = {10.3390/mca22010019},
	language = {en},
	number = {1},

	journal = {Mathematical and Computational Applications},
	author = {Chen, Man and Zhang, Zheng and Cui, Cen},
	month = feb,
	year = {2017},
	pages = {19},
}

@article{morris_using_2019,
	title = {Using simulation studies to evaluate statistical methods},
	volume = {38},
	issn = {0277-6715, 1097-0258},
	doi = {10.1002/sim.8086},
	language = {en},
	number = {11},

	journal = {Statistics in Medicine},
	author = {Morris, Tim P. and White, Ian R. and Crowther, Michael J.},
	month = may,
	year = {2019},
	pages = {2074--2102},
}

@article{lau_competing_2009,
	title = {Competing {Risk} {Regression} {Models} for {Epidemiologic} {Data}},
	volume = {170},
	issn = {0002-9262, 1476-6256},
	doi = {10.1093/aje/kwp107},
	language = {en},
	number = {2},

	journal = {American Journal of Epidemiology},
	author = {Lau, B. and Cole, S. R. and Gange, S. J.},
	month = jul,
	year = {2009},
	pages = {244--256},
}

@article{cordeiro_bias_1994,
	title = {Bias correction in {ARMA} models},
	volume = {19},
	copyright = {https://www.elsevier.com/tdm/userlicense/1.0/},
	issn = {01677152},
	doi = {10.1016/0167-7152(94)90100-7},
	language = {en},
	number = {3},

	journal = {Statistics \& Probability Letters},
	author = {Cordeiro, Gauss M. and Klein, Ruben},
	month = feb,
	year = {1994},
	pages = {169--176},
}

@article{beyersmann_simulating_2009,
	title = {Simulating competing risks data in survival analysis},
	volume = {28},
	copyright = {http://onlinelibrary.wiley.com/termsAndConditions\#vor},
	issn = {0277-6715, 1097-0258},
	doi = {10.1002/sim.3516},
	language = {en},
	number = {6},

	journal = {Statistics in Medicine},
	author = {Beyersmann, Jan and Latouche, Aurélien and Buchholz, Anika and Schumacher, Martin},
	month = mar,
	year = {2009},
	pages = {956--971},
}

@article{putter_relation_2020,
	title = {On the relation between the cause‐specific hazard and the subdistribution rate for competing risks data: {The} {Fine}–{Gray} model revisited},
	volume = {62},
	issn = {0323-3847, 1521-4036},
	shorttitle = {On the relation between the cause‐specific hazard and the subdistribution rate for competing risks data},
	doi = {10.1002/bimj.201800274},
	language = {en},
	number = {3},
	journal = {Biometrical Journal},
	author = {Putter, Hein and Schumacher, Martin and Van Houwelingen, Hans C.},
	month = may,
	year = {2020},
	pages = {790--807},
}

@article{schemper_note_1996,
	title = {A note on quantifying follow-up in studies of failure time},
	volume = {17},
	copyright = {https://www.elsevier.com/tdm/userlicense/1.0/},
	issn = {01972456},
	doi = {10.1016/0197-2456(96)00075-X},
	language = {en},
	number = {4},
	urldate = {2026-11-19},
	journal = {Controlled Clinical Trials},
	author = {Schemper, Michael and Smith, Terry L.},
	month = aug,
	year = {1996},
	pages = {343--346},
}

@article{kaplan_nonparametric_1958,
  author  = {Kaplan, Edward L. and Meier, Paul},
  title   = {Nonparametric Estimation from Incomplete Observations},
  journal = {Journal of the American Statistical Association},
  year    = {1958},
  volume  = {53},
  number  = {282},
  pages   = {457--481},
  doi     = {10.1080/01621459.1958.10501452}
}

@article{mackinnon1998,
  author  = {MacKinnon, James G. and Smith, Jr., Anthony A.},
  title   = {Approximate bias correction in econometrics},
  journal = {Journal of Econometrics},
  volume  = {85},
  number  = {2},
  pages   = {205--230},
  year    = {1998},
  doi     = {10.1016/S0304-4076(97)00099-7}
}

@mastersthesis{schlosser_bias_2024,
  author  = {Schlosser, Anika},
  title   = {Bias corrected maximum likelihood estimation of parametric competing risks models for small data},
  school  = {Albert-Ludwigs-Universit\"at Freiburg},
  year    = {2024},
  type    = {Master's thesis},
  address = {Freiburg im Breisgau, Germany},
  month   = may
}

\clearpage

\setcounter{section}{0}
\setcounter{subsection}{0}
\setcounter{subsubsection}{0}
\setcounter{equation}{0}
\setcounter{table}{0}
\setcounter{figure}{0}

\renewcommand{\thesection}{S\arabic{section}}
\renewcommand{\thesubsection}{\thesection.\arabic{subsection}}
\renewcommand{\thesubsubsection}{\thesubsection.\arabic{subsubsection}}
\renewcommand{\theequation}{S\arabic{equation}}
\renewcommand{\thetable}{S\arabic{table}}
\renewcommand{\thefigure}{S\arabic{figure}}

\section*{\centering
Supplementary Material\\[0.4em]
Bias Correction for Weibull Competing-Risks Models with Sparse
Events: Parameter and Hazard Performance
}

\begin{center}
Paula Staudt,
Luke Breitner, 
Zoe Kristin Lange,
Holger Dette, 
Jan Hasenauer, 
Nadine Binder 
\end{center}

\section{Derivatives and numerical implementation of the Cox--Snell correction}
\label{sec:supp-derivatives}
In this section, we provide the derivatives and numerical expectations used to calculate the Cox--Snell correction in the log-shape--log-rate parametrization.

\subsection{One-observation log-likelihood}
\label{sec:supp-one-observation-loglik}
For cause $j$, define
\[
\gamma_j=\log k_j,
\qquad
\xi_j=\log\alpha_j,
\qquad
\bm\eta_j=(\gamma_j,\xi_j)^\top,
\]
so that
\[
k_j=\exp(\gamma_j),
\qquad
\alpha_j=\exp(\xi_j).
\]
For one observation with observed time $y>0$ and cause-specific event indicator
\[
 d_j=\mathbf{1}\{\Delta=j\},
\]
the contribution involving the parameters of cause $j$ is
\begin{equation*}
 \ell_j(\gamma_j,\xi_j;y,d_j)
 =
 d_j
 \left\{
  \gamma_j+\xi_j+
  \bigl(\exp(\gamma_j)-1\bigr)\log y
 \right\}
 -
 \exp(\xi_j)y^{\exp(\gamma_j)}.
\end{equation*}
An event from another cause and a censored observation both have $d_j=0$ for the target cause.
To simplify the derivatives, write
\begin{equation*}
 r_j(y)=k_j\log y,
 \qquad
 z_j(y)=\alpha_jy^{k_j}.
\end{equation*}

\subsection{Score and higher-order derivatives}
\label{sec:supp-score-derivatives}
Let the first and second coordinates within a cause-specific block correspond to $\gamma_j$ and $\xi_j$, respectively. 
The one-observation score components are
\begin{align}
 u_{\gamma_j}
 &=
 \frac{\partial\ell_j}{\partial\gamma_j}
 =
 d_j\{1+r_j(y)\}-z_j(y)r_j(y),
 \label{eq:supp-score-eta}\\
 u_{\xi_j}
 &=
 \frac{\partial\ell_j}{\partial\xi_j}
 =
 d_j-z_j(y).
 \label{eq:supp-score-xi}
\end{align}
The second derivatives are
\begin{align}
 u_{\gamma_j\gamma_j}
 &=
 d_jr_j(y)
 -
 z_j(y)\{r_j(y)^2+r_j(y)\},
 \label{eq:supp-hessian-etaeta}\\
 u_{\gamma_j\xi_j}
 =
 u_{\xi_j\gamma_j}
 &=
 -z_j(y)r_j(y),
 \label{eq:supp-hessian-etaxi}\\
 u_{\xi_j\xi_j}
 &=
 -z_j(y).
 \label{eq:supp-hessian-xixi}
\end{align}
The distinct third derivatives are
\begin{align}
 u_{\gamma_j\gamma_j\gamma_j}
 &=
 d_jr_j(y)
 -
 z_j(y)
 \{r_j(y)^3+3r_j(y)^2+r_j(y)\},
 \label{eq:supp-third-etaetaeta}\\
 u_{\gamma_j\gamma_j\xi_j}
 &=
 -z_j(y)\{r_j(y)^2+r_j(y)\},
 \label{eq:supp-third-etaetaxi}\\
 u_{\gamma_j\xi_j\xi_j}
 &=
 -z_j(y)r_j(y),
 \label{eq:supp-third-etaxixi}\\
 u_{\xi_j\xi_j\xi_j}
 &=
 -z_j(y).
 \label{eq:supp-third-xixixi}
\end{align}
All other entries of the third-derivative tensor follow from symmetry of mixed partial derivatives.

\subsection{Expectations under administrative type-I censoring}
\label{sec:supp-type1-expectations}
The following calculations specialize the general independent-censoring formulation in the main manuscript to the administrative type-I censoring used in the simulation studies. 
The derivative expressions and the Cox--Snell correction formula remain unchanged under independent random right censoring. 
Only the expectation operator changes. 
The corresponding reverse-Kaplan--Meier plug-in implementation for the WIHS analysis is described in Supplementary Section~\ref{sec:supp-rkm}.
Although the derivatives in Equations~\eqref{eq:supp-score-eta}--\eqref{eq:supp-third-xixixi} involve only the parameters of cause $j$, their expectations depend on all causes.

For $J$ competing causes, define
\[
 h_c(t)=k_c\alpha_ct^{k_c-1}
\]
and
\[
S(t;\bm\theta)
=
\exp\left\{
-\sum_{\ell=1}^{J}\alpha_\ell t^{k_\ell}
\right\}.
\]
Under administrative censoring at $\tau$, the expectation of an arbitrary one-observation function $g(Y,D_j)$ for target cause $j$ is
\begin{align}
\E_{\bm\theta}\{g(Y,D_j)\}
&=
\int_0^\tau
g(t,1)h_j(t)S(t;\bm\theta)\dd t
\nonumber\\
&\quad+
\sum_{\substack{c=1\\c\neq j}}^{J}
\int_0^\tau
g(t,0)h_c(t)S(t;\bm\theta)\dd t
+
g(\tau,0)S(\tau;\bm\theta).
\label{eq:supp-cr-expectation}
\end{align}
The first term corresponds to an event from the target cause, the second to events from the other causes, and the final term to administrative censoring. 
As numerical checks on Equation~\eqref{eq:supp-cr-expectation}, setting $g\equiv1$ must give
\[
\E_{\bm\theta}(1)=1,
\]
and applying the expectation to either score component must give
\[
\E_{\bm\theta}(u_{\gamma_j})=0,
\qquad
\E_{\bm\theta}(u_{\xi_j})=0.
\]

\subsection{Expected information and Cox--Snell cumulants}
\label{sec:supp-information-cumulants}
Let $p,q,u\in\{1,2\}$ index the components of $(\gamma_j,\xi_j)$, with index $1$ corresponding to $\gamma_j$ and index $2$ to $\xi_j$. Accordingly, $u_p$, $u_{pq}$, and $u_{pqu}$ denote the corresponding first, second, and third one-observation derivatives listed above.
For a sample of $n$ iid observations, define
\begin{align*}
\kappa_{pq}^{[j]}
&=
n\E_{\bm\theta}(u_{pq}),\\
\kappa_{pqu}^{[j]}
&=
n\E_{\bm\theta}(u_{pqu}),\\
\kappa_{pq,u}^{[j]}
&=
n\E_{\bm\theta}(u_{pq}u_u).
\end{align*}
The last equality agrees with the full-sample definition $\E(U_{pq}^{[j]}U_u^{[j]})$ because cross-observation terms contain the expected score and therefore vanish when $\E_{\bm\theta}(u_u)=0$.

The representation as $n$ times a one-observation expectation uses the common censoring distribution assumed here.
For independent observations with non-identically distributed
censoring times, the full-sample cumulants are instead obtained by summing the individual contributions, while the Cox--Snell bias formula remains unchanged.

The expected-information matrix for cause $j$ is
\begin{equation*}
\bm K_j
=
-\left\{\kappa_{pq}^{[j]}\right\}_{p,q=1}^{2}.
\end{equation*}
Using Equations~\eqref{eq:supp-hessian-etaeta}--
\eqref{eq:supp-hessian-xixi}, this can be written as
\begin{equation*}
 \bm K_j
 =
 n\E_{\bm\theta}
 \left[
 \begin{pmatrix}
  -d_jr_j+z_j(r_j^2+r_j) & z_jr_j\\
  z_jr_j                 & z_j
 \end{pmatrix}
 \right],
\end{equation*}
where $r_j=r_j(Y)$ and $z_j=z_j(Y)$.
We assume that each $\bm K_j$ is positive definite and hence nonsingular.

Cross-cause second derivatives are identically zero. 
Consequently, the expected-information matrix for the full parameter vector is block diagonal:
\begin{equation*}
 \bm K
 =
 \operatorname{blockdiag}
 \left(
  \bm K_1,\ldots,\bm K_J
 \right).
\end{equation*}

For a target component belonging to cause $j$, the first inverse-information factor in the Cox--Snell contraction restricts its paired derivative index to the block of cause $j$, whereas the second inverse-information factor restricts its two indices to the same cause-specific block. 
If that block belongs to another cause, the resulting cross-cause second derivative is identically zero.
Consequently, the bias calculation can be performed separately within each two-dimensional cause-specific block.  
This block reduction does not imply stochastic independence between the cause-specific estimators, because all expectations in Equation~\eqref{eq:supp-cr-expectation} involve the common overall survival function $S(t)$.

\subsection{Construction of the Cox--Snell matrix}
\label{sec:supp-cs-matrix}
For $u\in\{1,2\}$, define the $2\times2$ matrix
$\bm A_j^{(u)}$ by
\begin{equation}
[\bm A_j^{(u)}]_{pq}
=
\frac{1}{2}\kappa_{pqu}^{[j]}
+
\kappa_{pq,u}^{[j]},
\qquad p,q\in\{1,2\}.
\label{eq:supp-A-block}
\end{equation}
Under the usual regularity conditions, the equivalent representation of \citet{cordeiro_bias_1994} is
\begin{equation*}
[\bm A_j^{(u)}]_{pq}
=
\frac{\partial\kappa_{pq}^{[j]}}
     {\partial[\bm\eta_j]_u}
-
\frac{1}{2}\kappa_{pqu}^{[j]}.
\end{equation*}
The implementation uses Equation~\eqref{eq:supp-A-block} directly.
The two matrices are concatenated as
\begin{equation*}
\bm A_j
=
[\bm A_j^{(1)}\mid\bm A_j^{(2)}].
\end{equation*}
Let $\operatorname{vec}$ denote column-major vectorization. For a
$2\times2$ matrix $\bm V$,
\[
\operatorname{vec}(\bm V)
=
(V_{11},V_{21},V_{12},V_{22})^\top.
\]
The estimated leading bias is
\begin{equation}
\widehat{\bm b}_j
=
\widehat{\bm K}_j^{-1}
\widehat{\bm A}_j
\operatorname{vec}
\left(
\widehat{\bm K}_j^{-1}
\right).
\label{eq:supp-block-bias}
\end{equation}
The corrected log-parameter estimate is
\begin{equation*}
 \widehat{\bm\eta}_{j,\mathrm{CS}}
 =
 \begin{pmatrix}
  \log\widehat k_j\\
  \log\widehat\alpha_j
 \end{pmatrix}
 -
 \widehat{\bm b}_j.
\end{equation*}
All quantities carrying hats in
Equation~\eqref{eq:supp-block-bias} are evaluated at the complete vector of maximum likelihood estimates
\[
 (\widehat k_1,\widehat\alpha_1,\ldots,
   \widehat k_J,\widehat\alpha_J).
\]

\subsection{Numerical evaluation}
\label{sec:supp-numerical-evaluation}
For the simulation studies with administrative type-I censoring, the expectations in Equation~\eqref{eq:supp-cr-expectation} were evaluated at the joint MLE $\widehat{\bm\theta}$ using adaptive numerical quadrature. 
In the following, all parameter-dependent quantities in the integrand are evaluated at $\widehat{\bm\theta}$; for simplicity, the parameter arguments of $h_c(t)$ and $S(t)$ are suppressed.

When one or more fitted shape parameters are smaller than one, an event density may be singular at zero. 
To regularize the numerical integration without changing the expectation, the transformation
\begin{equation*}
t=\tau x^\rho,
\qquad
\rho=\frac{2}{\min_{\ell}\widehat k_\ell},
\qquad
0\leq x\leq1
\end{equation*}
was used. 
For an event from cause $c$, the corresponding integral becomes
\begin{align*}
&\int_0^\tau
g\!\left(t,\mathbf{1}(c=j)\right)
h_c(t)S(t)
\dd t
\nonumber\\
&\qquad =
\int_0^1
g\!\left(
\tau x^\rho,\mathbf{1}(c=j)
\right)
h_c(\tau x^\rho)
S(\tau x^\rho)
\tau\rho x^{\rho-1}
\dd x.
\end{align*}
The censored contribution remained
\[
g(\tau,0)S(\tau).
\]
The transformed integrals were calculated using adaptive quadrature with absolute tolerance $10^{-8}$, relative tolerance $10^{-7}$, and a maximum of 250 integration subintervals. 
The cause-specific block was rejected if its condition number was non-finite or if
\begin{equation*}
 \operatorname{cond}(\widehat{\bm K}_j)>10^{12}.
\end{equation*}
The analytical score, Hessian, and third derivatives were checked against central finite-difference approximations. 
The expectation implementation was additionally checked by verifying unit total probability and an expected score numerically close to zero.

\section{Details on methods for the simulation studies}
\label{sec:supp-simulation-methods}
This section provides supporting details for the simulation analyses. 
It documents the construction of the full-precision parameter values used in the competing-risks data-generating mechanism and the calculation of Monte Carlo standard errors for the reported performance measures.

\subsection{Data-generating parameters for the competing-risks simulation}
\label{sec:supp-dgm-parameters}
The Weibull parameters were derived from the estimates reported by \citet{mollenhoff_testing_2024}. 
The reported values were
\[
(\log k_1,\log k_2,\log k_3)
=
 (-0.112,\,-0.380,\,0.097)
\]
and 
\[
 (\lambda_1,\lambda_2,\lambda_3)
 =
 (1304.5,\;3098.3,\;2894.8),
\]
where $\lambda_j$ denotes the Weibull scale parameter.
Under the shape--rate parametrization used in the present study, the parameters were calculated as
\[
k_j=\exp(\log k_j),
\qquad
\alpha_j=\lambda_j^{-k_j}.
\]
This gave
\[
 (k_1,k_2,k_3)
 =
 (0.8940442575003572,\;
  0.6838614092123558,\;
  1.1018603736210106)
\]
and
\[
 (\alpha_1,\alpha_2,\alpha_3)
 =
 (0.0016392874258589925,\;
  0.004097843667868368,\;
  0.0001533838645655433).
\]
The transformed values were used without further rounding for data generation. 
Because the input values reported in the source publication were rounded, the values above are transformations of the published values rather than of the original full-precision estimates.

\subsection{Monte Carlo standard errors}
\label{sec:supp-mcse}
Monte Carlo standard errors were calculated following the simulation-study recommendations of \citet{morris_using_2019}. For a scalar parameter $\theta$, define the replication-specific estimation error and squared error as
\[
 e_r=\widehat\theta_r-\theta,
 \qquad
 q_r=e_r^2,
 \qquad
 r=1,\ldots,R_v,
\]
where $R_v$ denotes the number of valid replications contributing to the corresponding Monte Carlo summary. 
Paired comparisons were restricted to
replications for which both methods were valid. 
Let $s(x_1,\ldots,x_{R_v})$ denote the sample standard deviation of the replication-specific values.
The Monte Carlo standard error of empirical bias was calculated as
\begin{equation*}
 \operatorname{MCSE}
 \left\{
  \widehat{\operatorname{Bias}}(\widehat\theta)
 \right\}
 =
 \frac{s(e_1,\ldots,e_{R_v})}{\sqrt{R_v}}.
\end{equation*}
The Monte Carlo standard error of empirical MSE was calculated as
\begin{equation*}
 \operatorname{MCSE}
 \left\{
  \widehat{\operatorname{MSE}}(\widehat\theta)
 \right\}
 =
 \frac{s(q_1,\ldots,q_{R_v})}{\sqrt{R_v}}.
\end{equation*}
Because RMSE is the square root of empirical MSE, its Monte Carlo standard error was approximated using the delta method:
\begin{equation*}
 \operatorname{MCSE}
 \left\{
  \widehat{\operatorname{RMSE}}(\widehat\theta)
 \right\}
 \approx
 \frac{s(q_1,\ldots,q_{R_v})}
 {2\sqrt{R_v}\,
  \widehat{\operatorname{RMSE}}(\widehat\theta)}.
\end{equation*}
For cause $j$, the Monte Carlo standard error of mean IAE was calculated as
\begin{equation*}
 \operatorname{MCSE}
 \left(
  \overline{\operatorname{IAE}}_j
 \right)
 =
 \frac{
  s(\operatorname{IAE}_{j1},\ldots,
    \operatorname{IAE}_{jR_v})
 }{\sqrt{R_v}}.
\end{equation*}
For a binary replication-specific indicator $I_r\in\{0,1\}$, the empirical proportion and its approximate Monte Carlo standard error were calculated as
\begin{equation}
 \widehat p
 =
 \frac{1}{R_v}\sum_{r=1}^{R_v}I_r,
 \qquad
 \operatorname{MCSE}(\widehat p)
 =
 \sqrt{
  \frac{\widehat p(1-\widehat p)}{R_v}
 }.
 \label{eq:supp-mcse-proportion}
\end{equation}
For conditional proportions, the denominator is the number of valid replications satisfying the stated condition. 
When a proportion was reported as a percentage, its Monte Carlo standard error was multiplied by 100. 
For the WIHS subsampling summaries, the corresponding number of subsamples was $R_v=100$.

\section{Additional insights into parameter and hazard performance}
\label{sec:supp-parameter-hazard}
This section provides additional analyses of the competing-risks simulations. 
We examine the log-scale correction at larger sample sizes, use a constant-hazard reference case to clarify the relationship between parameter and hazard errors, characterize the tail behaviour of CS hazard IAE for the sparse third cause, and investigate parameter--hazard performance at the replication level under Weibull hazards.

\subsection{Additional simulation scenarios}
\label{sec:supp-additional-simulations}
To examine the performance of the Cox--Snell correction at a larger sample size, we repeated the primary simulation scenario with $n=500$ and $n=800$. 
The data-generating parameters, administrative censoring time $\tau=90$, minimum requirement of two observed events per cause, and numerical validity criteria were the same as in the primary simulation.
Of the 10000 replications, 9995 were retained for $n=500$ and all were retained for $n=800$. The five exclusions for $n=500$ resulted from fewer than two cause-3 events.
Despite the larger sample sizes, the censoring rate remained approximately 81.7\%. 
The mean event counts were approximately 41, 41, and 10 for $n=500$ and 66, 65, and 16 for $n=800$, indicating limited cause-specific event information, particularly for cause 3.

For each log-transformed parameter, Table~\ref{tab:cr-log-validation-additional} reports the MLE bias observed across the simulated replications, the average MLE bias estimated by the Cox--Snell formula, and the bias observed after correction.
A smaller absolute bias after correction indicates that the mean CS estimate is closer to the true parameter value than the mean MLE.

\begin{table}[!t]
\centering
\scriptsize
\setlength{\tabcolsep}{2.5pt}
\renewcommand{\arraystretch}{1.08}

\caption{Validation of the Cox--Snell bias correction for the log-shape and log-rate parameters in the additional simulation
scenarios. Boldface identifies the smaller absolute simulation-based
bias in the comparison between MLE and the Cox--Snell-corrected
estimator.}
\label{tab:cr-log-validation-additional}
\begin{tabular*}{\textwidth}{
@{\extracolsep{\fill}}
ccccrrr
@{}
}
\toprule
$n$
& Cause
& \shortstack{Mean\\events}
& Parameter
& \shortstack{MLE bias\\from simulation}
& \shortstack{MLE bias\\estimated by CS}
& \shortstack{CS bias\\from simulation}\\
\midrule
\multirow{6}{*}{500}
& \multirow{2}{*}{1}
& \multirow{2}{*}{41}
& $\log k_1$
& $0.0130$
& $0.0119$
& $\mathbf{0.0011}$\\

&
&
& $\log \alpha_1$
& $-0.1143$
& $-0.1084$
& $\mathbf{-0.0059}$\\

\cmidrule(lr){2-7}

&
\multirow{2}{*}{2}
& \multirow{2}{*}{41}
& $\log k_2$
& $0.0125$
& $0.0120$
& $\mathbf{0.0004}$\\

&
&
& $\log \alpha_2$
& $-0.0904$
& $-0.0870$
& $\mathbf{-0.0034}$\\

\cmidrule(lr){2-7}

&
\multirow{2}{*}{3}
& \multirow{2}{*}{10}
& $\log k_3$
& $0.0550$
& $0.0545$
& $\mathbf{0.0005}$\\

&
&
& $\log \alpha_3$
& $-0.6759$
& $-0.6833$
& $\mathbf{0.0074}$\\

\midrule

\multirow{6}{*}{800}
& \multirow{2}{*}{1}
& \multirow{2}{*}{66}
& $\log k_1$
& $0.0086$
& $0.0073$
& $\mathbf{0.0012}$\\

&
&
& $\log \alpha_1$
& $-0.0729$
& $-0.0665$
& $\mathbf{-0.0063}$\\

\cmidrule(lr){2-7}

&
\multirow{2}{*}{2}
& \multirow{2}{*}{65}
& $\log k_2$
& $0.0048$
& $0.0075$
& $\mathbf{-0.0026}$\\

&
&
& $\log \alpha_2$
& $-0.0465$
& $-0.0533$
& $\mathbf{0.0068}$\\

\cmidrule(lr){2-7}

&
\multirow{2}{*}{3}
& \multirow{2}{*}{16}
& $\log k_3$
& $0.0283$
& $0.0324$
& $\mathbf{-0.0040}$\\

&
&
& $\log \alpha_3$
& $-0.3533$
& $-0.3781$
& $\mathbf{0.0248}$\\
\bottomrule
\end{tabular*}
\end{table}
For both sample sizes, the Cox--Snell correction reduced the absolute bias for all six log-transformed parameters. 
Thus, the mean CS estimate was closer to the true value than the mean MLE for every parameter considered. 
The absolute MLE biases also decreased as the sample size increased.

\subsection{Constant-hazard reference case}
\label{sec:supp-constant-hazards}
To illustrate the relationship between parameter and hazard error in a setting without shape--rate interaction, we considered a competing-risks model with constant cause-specific hazards. The shape parameters were fixed at
\[
 k_1=k_2=k_3=1
\]
in both data generation and estimation and were not estimated. 
Consequently, only the cause-specific rates $\alpha_j$ were estimated.

The simulation used $n=210$, administrative censoring at $\tau=90$, and 10000 requested replications with seed 5. 
Replications required at least one observed event per cause and valid numerical results for all methods.
Of these, 9991 replications were valid. 
The true rates were chosen to match the common exponential competing-risks model considered in Scenario 1 of ~\citet{mollenhoff_testing_2024}:
\[
 \alpha_1=0.0010,
 \qquad
 \alpha_2=0.0011,
 \qquad
 \alpha_3=0.0004.
\]
Table~\ref{tab:supp-constant-parameters} reports the mean and median rate estimates, and Table~\ref{tab:supp-constant-iae} reports the corresponding mean and median hazard IAE. 
In this illustrative setting, CS+TB had a smaller absolute empirical mean bias and a smaller mean hazard IAE than MLE for all three causes.
\begin{table}[!t]
\centering
\small
\setlength{\tabcolsep}{5pt}
\renewcommand{\arraystretch}{1.08}
\caption{Mean and median rate estimates in the constant-hazard simulation.
The shape parameters were fixed at $k_j=1$ and were not estimated. 
Boldface identifies, in the comparison between MLE and CS+TB, the estimate closer to the true rate. Comparisons were based on unrounded values. 
CS is reported for completeness but is not included in the boldface comparison.}
\label{tab:supp-constant-parameters}
\begin{tabular*}{\textwidth}{
@{\extracolsep{\fill}}
clrrr
@{}
}
\toprule
Parameter
& Method
& Truth
& Mean estimate
& Median estimate\\
\midrule

\multirow{3}{*}{$\alpha_1$}
& MLE
& \multirow{3}{*}{0.00100000}
& 0.00100204
& $\mathbf{0.00099595}$\\
& CS
&
& 0.00102942
& 0.00102321\\
& CS+TB
&
& $\mathbf{0.00099993}$
& 0.00099384\\

\midrule

\multirow{3}{*}{$\alpha_2$}
& MLE
& \multirow{3}{*}{0.00110000}
& 0.00110478
& $\mathbf{0.00109817}$\\
& CS
&
& 0.00113185
& 0.00112509\\
& CS+TB
&
& $\mathbf{0.00110236}$
& 0.00109577\\

\midrule

\multirow{3}{*}{$\alpha_3$}
& MLE
& \multirow{3}{*}{0.00040000}
& 0.00039975
& 0.00040298\\
& CS
&
& 0.00042958
& 0.00043204\\
& CS+TB
&
& $\mathbf{0.00039996}$
& $\mathbf{0.00040295}$\\

\bottomrule
\end{tabular*}
\end{table}

\begin{table}[!t]
\centering
\small
\setlength{\tabcolsep}{5pt}
\renewcommand{\arraystretch}{1.08}

\caption{Mean and median replication-specific hazard IAE in the constant-hazard simulation. 
Boldface identifies the smaller IAE in the comparison between MLE and CS+TB. 
CS is reported for completeness but is not included in the boldface comparison.}
\label{tab:supp-constant-iae}

\begin{tabular*}{\textwidth}{
@{\extracolsep{\fill}}
clrr
@{}
}
\toprule
Cause
& Method
& Mean IAE
& Median IAE\\
\midrule

\multirow{3}{*}{1}
& MLE
& 0.01737
& 0.01530\\
& CS
& 0.01742
& 0.01434\\
& CS+TB
& $\mathbf{0.01732}$
& $\mathbf{0.01526}$\\

\midrule

\multirow{3}{*}{2}
& MLE
& 0.01806
& $\mathbf{0.01494}$\\
& CS
& 0.01808
& 0.01524\\
& CS+TB
& $\mathbf{0.01801}$
& 0.01497\\

\midrule

\multirow{3}{*}{3}
& MLE
& 0.01095
& 0.00945\\
& CS
& 0.01094
& 0.00891\\
& CS+TB
& $\mathbf{0.01089}$
& $\mathbf{0.00939}$\\
\bottomrule
\end{tabular*}
\end{table}
Because $k_j=1$ is fixed, the true and estimated cause-specific hazards are constant over time:
\[
 h_j(t)=\alpha_j,
 \qquad
 \widehat h_{jr}(t)=\widehat\alpha_{jr}.
\]
For replication $r$,
\begin{align*}
 \operatorname{IAE}_{jr}
 &=
 \int_0^\tau
 \left|
  \widehat h_{jr}(t)-h_j(t)
 \right|
 \dd t
 \\
 &=
 \int_0^\tau
 \left|
  \widehat\alpha_{jr}-\alpha_j
 \right|
 \dd t
 =
 \tau
 \left|
  \widehat\alpha_{jr}-\alpha_j
 \right|.
\end{align*}
Because the hazard is constant and nonsingular at $t=0$, IAE was evaluated over the full interval $[0,\tau]$ in this reference case.
Thus, within an individual replication, CS+TB has a smaller hazard IAE than MLE if and only if it has a smaller absolute rate error:
\[
 \operatorname{IAE}_{jr,\mathrm{CS+TB}}
 <
 \operatorname{IAE}_{jr,\mathrm{MLE}}
 \quad\Longleftrightarrow\quad
 \left|
  \widehat\alpha_{jr,\mathrm{CS+TB}}-\alpha_j
 \right|
 <
 \left|
  \widehat\alpha_{jr,\mathrm{MLE}}-\alpha_j
 \right|.
\]
For $\alpha_1$, CS+TB had the smaller absolute rate error in 4921 of 9991 valid replications ($49.25\%$). The corresponding numbers were 4962 ($49.66\%$) for $\alpha_2$ and 9956 ($99.65\%$) for $\alpha_3$. 
In each of these replications, CS+TB necessarily also had the
smaller hazard IAE.
This exact replication-level equivalence concerns absolute errors. 
It does not imply that a smaller signed empirical mean bias must produce a smaller mean IAE, because positive and negative parameter errors can cancel when bias is averaged across replications. 
In the present simulation, CS+TB nevertheless had both a smaller absolute empirical mean bias and a smaller mean IAE for all three causes.

\subsection{Tail behaviour for the sparse third cause}
\label{sec:supp-cause3-tail}
For directly back-transformed CS the cause-3 hazard IAE was strongly right-skewed: its median was 0.0311, whereas its mean was 46166934, its 99th percentile was 11.08 and its maximum was $8.73\times10^8$.
Of the 92 replications above the 99th percentile, 76 contained exactly two cause-3 events.
Thus, the extreme mean was driven by a small number of particularly sparse replications rather than by uniformly large CS hazard errors.

\subsection{Replication-specific performance under Weibull hazards}
\label{sec:supp-weibull-diagnostic}
The one-to-one relationship observed for constant hazards does not generally hold for Weibull hazards.
In the general model,
\begin{equation*}
  h_j(t)=k_j\alpha_jt^{k_j-1},
\end{equation*}
so the hazard depends jointly and nonlinearly on the shape $k_j$ and rate $\alpha_j$.
Estimation errors in the two parameters may reinforce or compensate one another.
Moreover, the effect of an error in $k_j$ changes over time through the term $t^{k_j-1}$.

\begin{figure}[!t]
\centering
\includegraphics[width=\textwidth]
{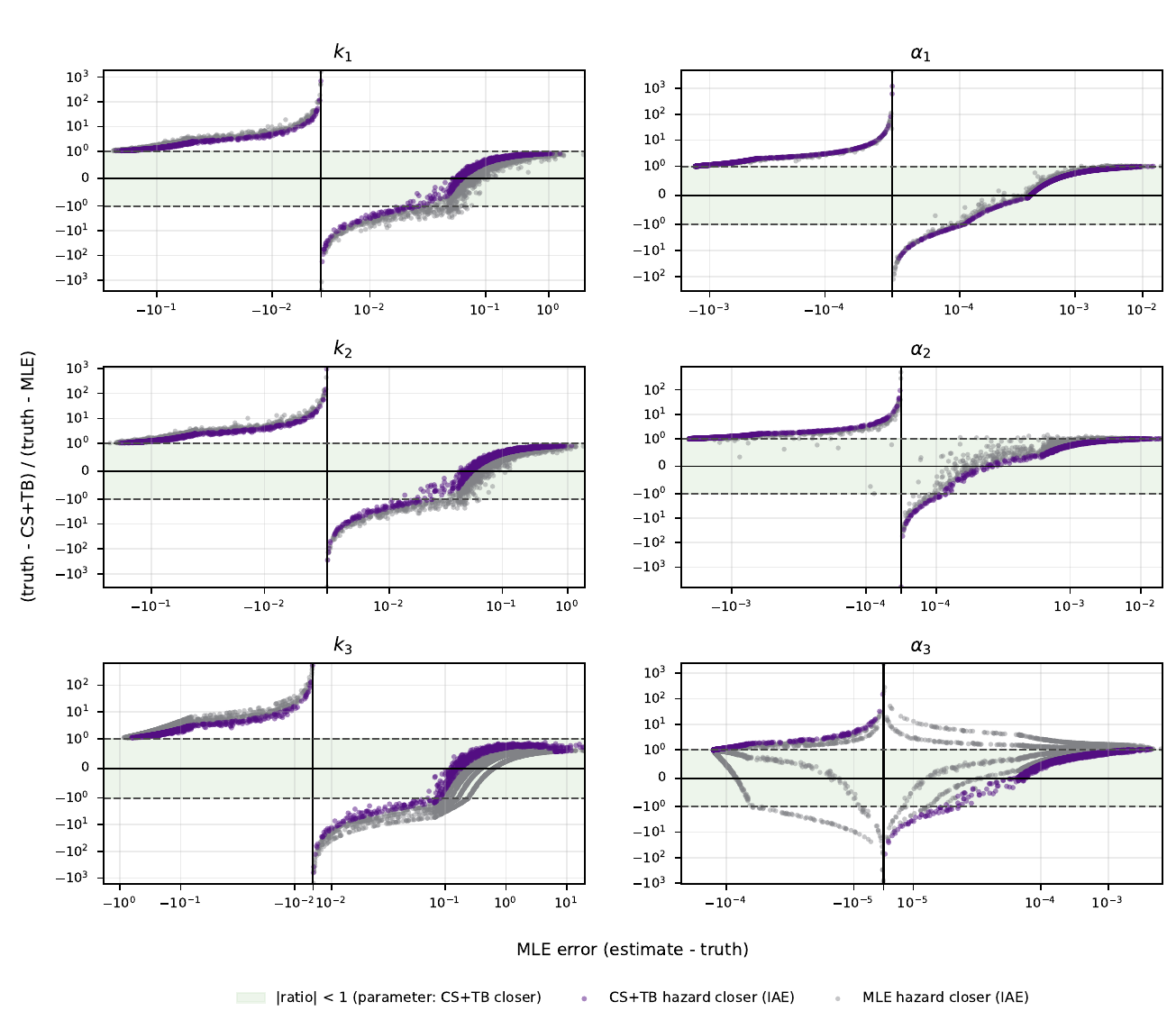}
\caption{Replication-specific relationship between parameter and hazard performance of CS+TB relative to MLE.
The horizontal coordinate is the signed MLE parameter error, and the vertical coordinate is the ratio of the signed CS+TB and MLE parameter errors.
The shaded region $|q_{\theta r}|<1$ indicates a smaller absolute parameter error under CS+TB.
Violet points indicate a smaller hazard IAE under CS+TB, whereas grey points indicate a smaller hazard IAE under MLE.
Symmetric logarithmic axes are used because both coordinates can be positive or negative and span several orders of magnitude.}
\label{fig:supp-cr-error-ratio}
\end{figure}

Supplementary Figure~\ref{fig:supp-cr-error-ratio} examines whether a smaller error of an individual Weibull parameter predicts a smaller hazard error.
For a scalar parameter $\theta$, the horizontal coordinate is its signed MLE error,
\begin{equation*}
  x_{\theta r}
  =
  \widehat\theta_{r,\mathrm{MLE}}-\theta,
\end{equation*}
and the vertical coordinate is the ratio of the signed CS+TB and MLE errors,
\begin{equation}
  q_{\theta r}
  =
  \frac{
    \widehat\theta_{r,\mathrm{CS+TB}}-\theta
  }{
    \widehat\theta_{r,\mathrm{MLE}}-\theta
  }.
  \label{eq:supp-relative-parameter-error}
\end{equation}
Ratios with $|\widehat\theta_{r,\mathrm{MLE}}-\theta| <10^{-8}\max(|\theta|,1)$ were omitted from the corresponding figure panel.
This affected only one point in the $\alpha_3$ panel of the primary simulation.
The shaded region
\[
|q_{\theta r}|<1
\]
therefore contains replications in which CS+TB had the smaller absolute parameter error.
Violet points indicate replications in which CS+TB also had the smaller hazard IAE, whereas grey points indicate a smaller hazard IAE under MLE.
If improving an individual parameter reliably improved the hazard curve, violet points would be concentrated within the shaded region and grey points outside it.
Figure~\ref{fig:supp-cr-error-ratio} shows no such clear separation.
Violet and grey points occur both inside and outside the shaded region.
Thus, a smaller absolute error of either $k_j$ or $\alpha_j$ alone does not reliably determine whether CS+TB or MLE produces the more accurate hazard curve.

Some curved structures in the figure arise when the MLE error in the denominator of Equation~\eqref{eq:supp-relative-parameter-error} is close to zero.
They are therefore properties of the error ratio and should not be interpreted as distinct estimation patterns.

\section{Comparison with the single-outcome setting}
\label{sec:supp-single}
This pattern is not unique to the competing-risks setting.
To illustrate this, we extend a type-I-censored single-outcome Weibull scenario studied by \citet{makalic_maximum_2023}, whose original analysis focused on parameter estimation, by additionally evaluating the estimated hazard function.

\subsection{Simulation design according to ADEMP}
The simulation study is reported according to the aims, data-generating mechanisms, estimands, methods, and performance measures (ADEMP) framework \citep{morris_using_2019}.

\subsubsection{Aims}
The aims were to reproduce the published bias and MSE results for the Weibull shape parameter under direct shape--scale Cox--Snell correction, to extend this comparison to hazard accuracy, and to evaluate the proposed CS+TB procedure in the single-outcome setting with $J=1$.

\subsubsection{Data-generating mechanisms}
Event times were generated according to
\begin{equation*}
 T_i
 =
 \lambda\{-\log(U_i)\}^{1/k},
 \qquad
 U_i\stackrel{\mathrm{iid}}{\sim}\operatorname{Unif}(0,1),
\end{equation*}
and administratively censored at
\begin{equation*}
 \tau
 =
 \lambda\{-\log(1-p)\}^{1/k},
\end{equation*}
where $p=\Pr(T_i\leq\tau)$ denotes the probability of observing an uncensored event.
Thus,
\[
Y_i=\min(T_i,\tau), \qquad \Delta_i=\mathbf{1}(T_i\leq\tau).
\]
We selected scenario 35:
\[
n=30,\qquad k=5,\qquad \lambda=1,\qquad p=0.30.
\]
The corresponding censoring time was
\[
\tau = \{-\log(0.70)\}^{1/5} = 0.81368.
\]
The scenario was selected as an illustrative sparse-event setting and the resulting hazard comparison should be interpreted as exploratory, not as a comprehensive evaluation across the original simulation grid.
We generated $R=10000$ replications using seed 500.
Failed or invalid replications were not replaced.

\subsubsection{Estimands and methods}
The parameter estimand used for reproducing the published results was the Weibull shape parameter $k$.
The functional estimand was the hazard
\begin{equation*}
 h(t)
 =
 \frac{k}{\lambda}
 \left(\frac{t}{\lambda}\right)^{k-1},
 \qquad
 0\leq t\leq\tau.
\end{equation*}
Makalic and Schmidt use the Weibull shape--scale parametrization
\begin{equation*}
 f(t;k,\lambda)
 =
 \frac{k}{\lambda}
 \left(\frac{t}{\lambda}\right)^{k-1}
 \exp\left\{-\left(\frac{t}{\lambda}\right)^k\right\},
 \qquad k,\lambda>0,
\end{equation*}
where $\lambda$ is the scale parameter.
This differs from the shape--rate parametrization used in the main analysis, for which
\[
\alpha=\lambda^{-k}, \qquad h(t)=k\alpha t^{k-1}.
\]
The direct Makalic--Schmidt correction was therefore implemented in $(k,\lambda)$ rather than in $(k,\alpha)$.
Each sample was analysed using the ordinary MLE and the direct Cox--Snell bias-corrected estimator of \citet{makalic_maximum_2023}, denoted direct scale CS.
Makalic and Schmidt define
\[
\boldsymbol{\theta}=(k,\lambda)^\top
\]
and obtain the bias-corrected estimator as
\begin{equation*}
 \widehat{\boldsymbol{\theta}}_{\mathrm{CS}}
 =
 \widehat{\boldsymbol{\theta}}_{\mathrm{ML}}
 -
 \widehat{\operatorname{Bias}}
 \left(
  \widehat{\boldsymbol{\theta}}_{\mathrm{ML}}
 \right).
\end{equation*}
Accordingly, both $k$ and $\lambda$ were corrected.
No additional transformation-bias adjustment was applied.
Although the corrected parameter pair was used to construct the hazard estimate, the parameter comparison was restricted to $k$, consistent with the simulation results reported by \citet{makalic_maximum_2023}.

For the additional evaluation with $J=1$, the same simulated data sets were analysed using the CS+TB procedure described in the main manuscript. The corresponding rate parameter in scenario 35 was
\[
\alpha=\lambda^{-k}=1.
\]
A replication was included if at least two uncensored events were observed and all estimates required for the corresponding comparisons were finite and strictly positive.
Of the 10000 requested replications,
$R_v=9995$ satisfied these criteria. Five were excluded because they contained fewer than two uncensored events.

\subsubsection{Performance measures}
For the shape parameter, the reproduced bias and MSE were compared descriptively with the values reported by \citet{makalic_maximum_2023}.
Monte Carlo standard errors were reported for the reproduced estimates to quantify simulation uncertainty, as recommended by \citet{morris_using_2019}.
Because Monte Carlo standard errors were not available for the published results, no formal statistical equivalence criterion was applied.
Published values were reported to three decimal places and therefore have a rounding uncertainty of up to $0.0005$.
Hazard error in replication $r$ was measured by
\begin{equation*}
 \operatorname{IAE}_r
 =
 \int_0^\tau
 \left|
  \widehat h_r(t)-h(t)
 \right|
 \dd t.
\end{equation*}
We report the mean and median IAE and the proportion of replications in which each method had the smaller IAE.

\subsection{Reproduction of the shape-parameter results}
Table~\ref{tab:single-parameters} compares the published and reproduced results for $k$.
\begin{table}[!t]
\centering
\scriptsize
\setlength{\tabcolsep}{4pt}
\renewcommand{\arraystretch}{1.08}

\caption{Published and reproduced bias and MSE of the Weibull shape estimator in scenario 35. Reproduced values are based on $R_v=9995$ paired-valid replications; parentheses contain Monte Carlo standard errors.
Within the published and reproduced results, boldface identifies the method with the smaller absolute bias or MSE.}
\label{tab:single-parameters}

\begin{tabular*}{\textwidth}{
@{\extracolsep{\fill}}
lrrrr
@{}
}
\toprule
Method
& \shortstack{Published\\bias}
& \shortstack{Reproduced bias\\(MCSE)}
& \shortstack{Published\\MSE}
& \shortstack{Reproduced MSE\\(MCSE)}\\
\midrule

MLE
& 0.653
& 0.6494 (0.0221)
& 5.621
& 5.3077 (0.2012)\\

Direct scale CS
& $\mathbf{-0.009}$
& $\mathbf{-0.0100}$ (0.0192)
& $\mathbf{3.788}$
& $\mathbf{3.6735}$ (0.1176)\\

\bottomrule
\end{tabular*}
\end{table}
The reproduced biases were close to the published values: the absolute differences were $0.0036$ for MLE and $0.0010$ for direct scale CS.
The reproduced MSEs were lower than the corresponding published values by $0.3133$ and $0.1145$, respectively.
Because Monte Carlo standard errors were not reported for the published results, these differences cannot be used for a formal assessment of statistical equivalence.
Descriptively, however, the reproduction recovered the principal pattern reported by \citet{makalic_maximum_2023}: direct scale CS substantially reduced both the bias and MSE of the Weibull shape estimator relative to MLE.

\subsection{Evaluation of the proposed procedure for
\texorpdfstring{$J=1$}{J=1}}

Table~\ref{tab:single-log-rate-parameters} compares MLE with the proposed
CS+TB procedure. CS+TB reduced the absolute empirical bias and RMSE of both
the shape and rate parameters.

\begin{table}[!t]
\centering
\small
\setlength{\tabcolsep}{5pt}
\renewcommand{\arraystretch}{1.08}

\caption{Parameter performance of MLE and the proposed CS+TB procedure in single-outcome scenario 35, based on $R_v=9995$ valid replications.
Boldface identifies the smaller absolute bias or RMSE within each parameter.}
\label{tab:single-log-rate-parameters}

\begin{tabular*}{\textwidth}{
@{\extracolsep{\fill}}
clrr
@{}
}
\toprule
Parameter
& Method
& Bias
& RMSE\\
\midrule

\multirow{2}{*}{$k$}
& MLE
& 0.6494
& 2.3039\\

& CS+TB
& $\mathbf{0.0401}$
& $\mathbf{1.9399}$\\

\midrule

\multirow{2}{*}{$\alpha$}
& MLE
& 0.3502
& 2.3648\\

& CS+TB
& $\mathbf{-0.0091}$
& $\mathbf{0.6084}$\\

\bottomrule
\end{tabular*}
\end{table}

\subsection{Hazard performance}
Table~\ref{tab:single-iae} compares the hazard performance of MLE, the direct shape--scale Cox--Snell correction, and the proposed CS+TB procedure.
For each method, the estimated hazard was constructed from its corresponding parameter estimates.
\vspace{-0.3cm}
\begin{table}[htbp]
\centering
\small
\setlength{\tabcolsep}{6pt}
\renewcommand{\arraystretch}{1.08}

\caption{Integrated absolute hazard error in single-outcome scenario 35, based on $R_v=9995$ valid replications. 
Direct scale CS denotes the published shape--scale correction, whereas CS+TB denotes the proposed log-shape--log-rate Cox--Snell correction followed by the transformation-bias adjustment.
Boldface identifies the smallest mean or median IAE.}
\label{tab:single-iae}

\begin{tabular*}{\textwidth}{
@{\extracolsep{\fill}}
lrr
@{}
}
\toprule
Method
& Mean IAE
& Median IAE\\
\midrule

MLE
& 0.12697
& $\mathbf{0.11388}$\\

Direct scale CS
& 0.13311
& 0.11588\\

CS+TB
& $\mathbf{0.12536}$
& 0.11913\\

\bottomrule
\end{tabular*}
\end{table}

\noindent
Direct scale CS increased both mean and median IAE relative to MLE. 
CS+TB produced a slightly smaller mean IAE than MLE, but its median IAE was larger. 
For the direct shape--scale comparison, MLE had the smaller IAE in $6698$ replications (67.0\%), whereas direct scale CS had the smaller IAE in 3297 replications (33.0\%). 
For the proposed procedure, MLE had the smaller IAE in 5603 replications (56.1\%), whereas CS+TB had the smaller IAE in 4392 replications (43.9\%). 
Thus, although direct scale CS improved estimation of $k$ and CS+TB improved estimation of both $k$ and $\alpha$, neither correction improved both IAE summaries or hazard accuracy in the majority of replications.
These results show that improvements in parameter performance need not translate into comparable improvements in functional estimation accuracy, even in a single-outcome setting.

\begin{figure}[!t]
\centering
\includegraphics[width=0.63\textwidth]
{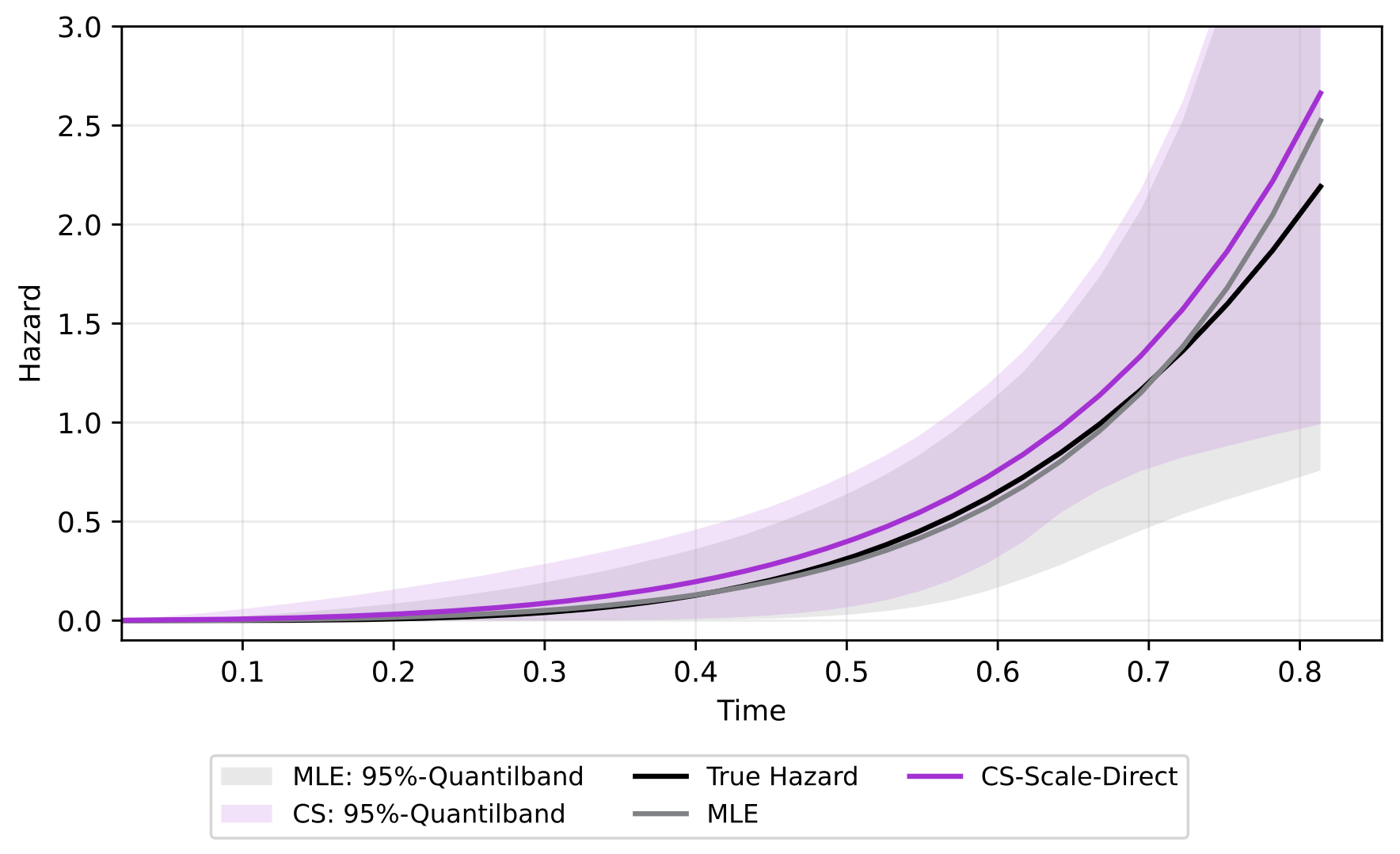}
\caption{True hazard and pointwise mean estimated hazards under MLE and direct scale CS in scenario 35. 
Shaded regions show empirical pointwise 2.5\%--97.5\%
quantile bands across the valid replications.}
\label{fig:single-hazards}
\end{figure}

To illustrate the implications of the reproduced parameter results for hazard estimation, Figure~\ref{fig:single-hazards} compares the true hazard with the pointwise mean MLE and direct scale CS estimates.

\section{Additional methods and results for the WIHS subsampling study}
\label{sec:supp-wihs}
This section provides additional methodological details and supporting results for the WIHS subsampling study.
We describe the construction and use of the reverse Kaplan--Meier working censoring distribution and report subsample-level parameter performance relative to the full-data MLE references.

\subsection{Reverse-Kaplan--Meier censoring distribution}
\label{sec:supp-rkm}
Because the WIHS data were not subject to common type-I censoring, the
censoring-time distribution was estimated from the complete data using the
reverse Kaplan--Meier estimator
\citep{kaplan_nonparametric_1958,schemper_note_1996}. Censoring observations
were treated as events, whereas events from either competing cause were
treated as censored observations.

Let $u_1<\cdots<u_L$ denote the distinct observed censoring times, and let
\[
R_\ell
=
\sum_i \mathbf{1}(Y_i\geq u_\ell),
\qquad
d_\ell^C
=
\sum_i
\mathbf{1}(Y_i=u_\ell,\bm d_i=\bm 0)
\]
be the corresponding risk-set size and number of censoring observations.
The reverse-Kaplan--Meier estimator of
$G_C(t)=\Pr(C>t)$ is
\begin{equation*}
\widehat G_C(t)
=
\prod_{u_\ell\leq t}
\left(1-\frac{d_\ell^C}{R_\ell}\right),
\qquad
\widetilde p_\ell
=
\widehat G_C(u_\ell-)
\frac{d_\ell^C}{R_\ell},
\end{equation*}
where $\widetilde p_\ell$ is the estimated probability mass at $u_\ell$.
To obtain a proper discrete working censoring distribution on the observed
follow-up interval, the remaining probability mass
\[
 1-\sum_{\ell=1}^L\widetilde p_\ell
\]
was assigned to
\[
 \tau=\max_iY_i=10.8145\ \text{years}.
\]
This constitutes a pragmatic completion of the unidentified right tail of the censoring distribution. 
If $\tau$ was already an observed censoring time, the remaining probability was added to its existing mass. 
After combining coincident masses, let $(c_m,\widehat p_m)$, $m=1,\ldots,M$, denote the resulting support points and probability masses.
For the WIHS data, $M=114$ and
\[
 \sum_{m=1}^M\widehat p_m=1.
\]
The corresponding left-continuous survival function is
\[
 \widehat G_C(t-)
 =
 \sum_{m:c_m\geq t}\widehat p_m.
\]
Let $\Delta\in\{0,1,\ldots,J\}$ denote the observed outcome, where
$\Delta=0$ indicates censoring and $\Delta=q$ an event from cause $q$, and
define $D_j=\mathbf{1}(\Delta=j)$. Assuming that censoring is independent
of the competing event process, the expectation of a one-observation
function $g(Y,D_j)$ was evaluated as
\begin{align}
\E_{\bm\theta,\widehat G_C}\{g(Y,D_j)\}
&=
\sum_{q=1}^J
\int_0^\tau
g\!\left(t,\mathbf{1}(q=j)\right)
h_q(t;\bm\theta)
S(t;\bm\theta)
\widehat G_C(t-)\dd t
\nonumber\\
&\quad+
\sum_{m=1}^M
g(c_m,0)
S(c_m;\bm\theta)
\widehat p_m .
\label{eq:supp-rkm-expectation}
\end{align}
Equation~\eqref{eq:supp-rkm-expectation} is the discrete plug-in version of the general expectation under independent random right censoring presented in the main manuscript.
The integral term accounts for events from all competing causes, whereas the sum accounts for censoring. 
If the censoring distribution is a point mass at $\tau$, Equation~\eqref{eq:supp-rkm-expectation} reduces to the type-I censoring expectation used in the simulation study.

The censoring distribution was estimated once from the complete WIHS data and held fixed for the full-data and subsample corrections. 
The MLE itself
was calculated from the observed individual follow-up times; only the expectations entering the Cox--Snell correction used $\widehat G_C$.

Event-model quantities were evaluated at the corresponding
full-data or subsample MLE. The event integrals were evaluated by adaptive
quadrature with absolute tolerance $10^{-8}$, relative tolerance $10^{-7}$,
and the transformation
\[
t=\tau x^\rho,
\qquad
\rho
=
\frac{2}{\min_{1\leq q\leq J}\widehat k_q},
\qquad 0\leq x\leq1.
\]
Uncertainty from estimating $\widehat G_C$ was not propagated to the
reported results.

\subsection{Subsample-level parameter performance}
\label{sec:supp-wihs-parameter-performance}
For a parameter $\theta$, define
\begin{equation*}
 I_r
 =
 \mathbf{1}
 \left\{
 \left|
  \widehat\theta_{r,\mathrm{CS+TB}}
  -
  \widehat\theta_{\mathrm{full,MLE}}
 \right|
 <
 \left|
  \widehat\theta_{r,\mathrm{MLE}}
  -
  \widehat\theta_{\mathrm{full,MLE}}
 \right|
 \right\},
\end{equation*}
where $I_r=1$ indicates that CS+TB was closer to the full-data MLE reference than MLE in subsample $r$. 
The corresponding proportion was
\begin{equation*}
 \widehat\pi
 =
 \frac{1}{R}\sum_{r=1}^{R}I_r,
 \qquad R=100.
\end{equation*}
Its Monte Carlo standard error was calculated using Equation~\eqref{eq:supp-mcse-proportion} and multiplied by 100 when reported in percentage points.
For method $a$, reference RMSE was defined as
\begin{equation*}
 \operatorname{RMSE}^{\mathrm{ref}}_a
 =
 \left[
 \frac{1}{R}
 \sum_{r=1}^{R}
 \left(
  \widehat\theta_{r,a}
  -
  \widehat\theta_{\mathrm{full,MLE}}
 \right)^2
 \right]^{1/2}.
\end{equation*}
\begin{table}[!t]
\centering
\small
\setlength{\tabcolsep}{5pt}
\renewcommand{\arraystretch}{1.08}

\caption{Subsample-level parameter performance relative to the full-data MLE references. 
The column headed ``CS+TB closer'' gives the percentage of subsamples in which the absolute deviation of CS+TB from the reference was smaller than that of MLE; parentheses contain Monte Carlo standard errors in percentage points. 
Boldface identifies the smaller reference RMSE in the comparison between MLE and CS+TB.}
\label{tab:supp-wihs-subsample-performance}

\begin{tabular*}{\textwidth}{
@{\extracolsep{\fill}}
cclrrr
@{}
}
\toprule
$n$
& Cause
& Parameter
& \shortstack{CS+TB closer\\\% (MCSE)}
& \shortstack{MLE\\reference RMSE}
& \shortstack{CS+TB\\reference RMSE}\\
\midrule

\multirow{4}{*}{20}
& \multirow{2}{*}{1}
& $k$
& 50 (5.0)
& 0.2114
& \textbf{0.1789}\\

&
&
$\alpha$
& 54 (5.0)
& \textbf{0.04382}
& 0.04434\\

\cmidrule(lr){2-6}

&
\multirow{2}{*}{2}
& $k$
& 50 (5.0)
& 0.3135
& \textbf{0.2649}\\

&
&
$\alpha$
& 55 (5.0)
& \textbf{0.04562}
& 0.04651\\

\midrule

\multirow{4}{*}{30}
& \multirow{2}{*}{1}
& $k$
& 55 (5.0)
& 0.1457
& \textbf{0.1291}\\

&
&
$\alpha$
& 51 (5.0)
& \textbf{0.03691}
& 0.03737\\

\cmidrule(lr){2-6}

&
\multirow{2}{*}{2}
& $k$
& 49 (5.0)
& 0.2462
& \textbf{0.2267}\\

&
&
$\alpha$
& 54 (5.0)
& \textbf{0.04071}
& 0.04174\\

\bottomrule
\end{tabular*} 
\end{table}
As shown in Table~\ref{tab:supp-wihs-subsample-performance}, CS+TB was closer to the full-data parameter reference in 49\%--55\% of subsamples. Its reference RMSE was smaller than that of MLE for all four shape-parameter comparisons but slightly larger for all four rate-parameter
comparisons. 
Given MCSEs of approximately five percentage points, the observed proportions do not indicate a clear subsample-level advantage of either method.


\end{document}